\documentclass[10pt, final, journal, letterpaper, twocolumn]{IEEEtran}

\usepackage{amsmath,amssymb}
\usepackage[T1]{fontenc}
\usepackage{newtxtext,newtxmath}

\usepackage[colorlinks=true, citecolor=blue, linkcolor=black, urlcolor=black]{hyperref}
\usepackage{orcidlink}

\usepackage{graphicx}
\usepackage{stfloats}
\usepackage{dsfont}
\makeatletter
\let\paper@addtonextcol\@addtonextcol
\def\@addtonextcol{\begingroup\let\@dblbotlist\@empty\paper@addtonextcol\endgroup}
\makeatother
\usepackage{booktabs}
\usepackage{threeparttable}
\usepackage{xcolor}
\usepackage[labelformat=simple]{subcaption}
\usepackage[font=small]{caption}

\usepackage[acronym]{glossaries}

\newacronym{2d}{2D}{two-dimensional}
\newacronym{3d}{3D}{three-dimensional}
\newacronym{3gpp}{3GPP}{3rd generation partnership project}
\newacronym{3msk}{3MSK}{3-level minimum-shift-keying}
\newacronym{4g}{4G}{fourth-generation}
\newacronym{5g}{5G}{fifth-generation}
\newacronym{6dof}{6DoF}{six degrees of freedom}
\newacronym{6g}{6G}{sixth-generation}
\newacronym{abp}{ABP}{authentication by personalisation}
\newacronym{ac}{AC}{alternating current}
\newacronym{aci}{ACI}{adjacent channel interference}
\newacronym{aclr}{ACLR}{adjacent channel leakage ratio}
\newacronym{acpr}{ACPR}{adjacent channel power ratio}
\newacronym{adc}{ADC}{analog-to-digital converter}
\newacronym{adr}{ADR}{adaptive data rate}
\newacronym{aec}{AEC}{aluminum electrolytic capacitor}
\newacronym{aes}{AES}{Advanced Encryption Standard}
\newacronym{afe}{AFE}{analog front end}
\newacronym{ag}{AG}{array gain}
\newacronym{agc}{AGC}{automatic gain controller}
\newacronym{agps}{A-GPS}{Assisted Global Positioning System} %
\newacronym{ai}{AI}{artificial intelligence}
\newacronym{alk}{ALK}{Alkaline}
\newacronym{am}{AM}{amplitude modulation}
\newacronym{amam}{AM/AM}{amplitude modulation to amplitude modulation}
\newacronym{amc}{AMC}{automatic modulation classification}
\newacronym{amp}{AMP}{approximate message passing}
\newacronym{ampm}{AM/PM}{amplitude modulation to phase modulation}
\newacronym{aoa}{AOA}{angle-of-arrival}
\newacronym{aod}{AOD}{angle-of-departure}
\newacronym{ap}{AP}{access point}
\newacronym{api}{API}{application program interface}
\newacronym{apt}{APT}{acoustic power transfer}
\newacronym{apu}{APU}{access point unit}
\newacronym{ar}{AR}{augmented reality}
\newacronym{arima}{ARIMA}{Auto-Regressive Integrated Moving Average}
\newacronym{arp}{ARP}{Antenna Reference Point}
\newacronym{asic}{ASIC}{application specific integrated circuit}
\newacronym{ask}{ASK}{amplitude-shift keying}
\newacronym{at}{AT}{ATtention}
\newacronym{auv}{AUV}{autonomous underwater vehicle}
\newacronym{awg}{AWG}{arbitrary waveform generator}
\newacronym{awgn}{AWGN}{additive white Gaussian noise}
\newacronym{baw}{BAW}{bulk acoustic wave}
\newacronym{bb}{BB}{base-band}
\newacronym{bc}{BC}{backscatter communication}
\newacronym{bcjr}{BCJR}{Bahl-Cocke-Jelinek-Raviv}
\newacronym{bd}{BD}{backscatter device}
\newacronym{be}{BE}{Belgium}
\newacronym{ber}{BER}{bit error rate}
\newacronym{bf}{BF}{beamforming}
\newacronym{bfp}{BFP}{Block Floating Point}
\newacronym{bga}{BGA}{ball grid array}
\newacronym{bldc}{BLDC}{brushless DC}
\newacronym{bler}{BLER}{block error rate}
\newacronym{bod}{BOD}{Brown-Out Detection}
\newacronym{bom}{BOM}{bill of materials}
\newacronym{bpsk}{BPSK}{binary phase-shift keying}
\newacronym{brp}{BRP}{beam refinement process}
\newacronym{bs}{BS}{base station}
\newacronym{bsc}{BS}{Block Scaling}
\newacronym{bu}{BU}{booster unit}
\newacronym{bw}{BW}{bandwidth}
\newacronym{ca}{CA}{carrier emitter}
\newacronym{cad}{CAD}{channel activity detection}
\newacronym{cars}{CARS}{calibration reference signal}
\newacronym{cb}{CB}{conjugate beamforming}
\newacronym{cbm}{CBM}{condition based maintenance}
\newacronym{cc}{CC}{constant current}
\newacronym{ccdf}{CCDF}{complementary cumulative distribution function}
\newacronym{ccnn}{CCNN}{circular convolutional neural network}
\newacronym{ccs}{CCS}{correlative channel sounder}
\newacronym{cdf}{CDF}{cumulative distribution function}
\newacronym{cdma}{CDMA}{code division-multiple access}
\newacronym{cdrx}{CDRX}{connected mode DRX}
\newacronym{ce}{CE}{coverage enhancement}
\newacronym{ced}{CED}{cumulative energy density}
\newacronym{ceofdm}{CE-OFDM}{constant-envelope OFDM}
\newacronym{cf}{CF}{cell-free}
\newacronym{cfmmimo}{CF-mMIMO}{cell-free massive multiple-input multiple-output}
\newacronym{cfo}{CFO}{carrier frequency offset}
\newacronym{cir}{CIR}{channel impulse response}
\newacronym{cla}{CLA}{closed-loop approach}
\newacronym{clk}{CLK}{clock}
\newacronym{cmos}{CMOS}{complementary metal oxide semiconductor}
\newacronym{cnn}{CNN}{convolutional neural network}
\newacronym{co}{CO}{combinatorial optimization}
\newacronym{cordic}{CORDIC}{coordinate rotation digital computer}
\newacronym{cost}{COST}{commercial off-the-shelf}
\newacronym{cots}{COTS}{commercial off-the-shelf}
\newacronym{cp}{CP}{cyclic prefix}
\newacronym{cpe}{CPE}{common phase error}
\newacronym{cpfsk}{CPFSK}{continuous phase frequency shift keying}
\newacronym{cpm}{CPM}{continuous phase modulation}
\newacronym{cpt}{CPT}{capacitive power transfer}
\newacronym{cpu}{CPU}{central-processing unit}
\newacronym{cpw}{CPW}{coplanar waveguide}
\newacronym{cqi}{CQI}{channel quality indicator}
\newacronym{cr}{CR}{coding rate}
\newacronym{crc}{CRC}{cyclic redundancy check}
\newacronym{crlb}{CRLB}{Cram\'er-Rao lower bound}
\newacronym{crs}{CRS}{cell reference signal}
\newacronym{cs}{CS}{compressed sensing}
\newacronym{cse}{CSE}{channel state estimation}
\newacronym{csi}{CSI}{channel state information}
\newacronym{csp}{CSP}{contact service point}
\newacronym{css}{CSS}{chirp spread spectrum}
\newacronym{cu}{CU}{central unit}
\newacronym{cv}{CV}{constant voltage}
\newacronym{cw}{CW}{continuous wave}
\newacronym{d2d}{D2D}{device-to-device}
\newacronym{dab}{DAB}{Digital Audio Broadcasting}
\newacronym{dac}{DAC}{digital-to-analog converter}
\newacronym{daq}{DAQ}{data acquisition system}
\newacronym{das}{DAS}{distributed antenna systems}
\newacronym{dbpsk}{DBPSK}{Differential Binary Phase Shift Keying}
\newacronym{dc}{DC}{direct current}
\newacronym{dcc}{DCC}{dynamic cooperation clustering}
\newacronym{ddc}{DDC}{digital down conversion}
\newacronym{de}{DE}{drain efficiency}
\newacronym{dft}{DFT}{discrete Fourier transform}
\newacronym{dftsofdm}{DFT-s-OFDM}{discrete Fourier Transform spread OFDM}
\newacronym{dftsofdmfdss}{DFT-s-OFDM-FDSS}{DFT-s-OFDM with frequency-domain spectral shaping}
\newacronym{dftsofdmfdssse}{DFT-s-OFDM-FDSS-SE}{DFT-s-OFDM with FDSS and spectral extension}
\newacronym{dl}{DL}{downlink}
\newacronym{dlc}{DLC}{Distributed Laser Charging}
\newacronym{dli}{DLI}{direct link interference}
\newacronym{dlt}{DLT}{Distributed Ledger Technology}
\newacronym{dm}{DM}{diffuse multipath}
\newacronym{dma}{DMA}{Direct Memory Access}
\newacronym{dmac}{DMAC}{Direct Memory Access Controller}
\newacronym{dmc}{DMC}{diffuse multipath component}
\newacronym{dmimo}{D-MIMO}{distributed MIMO}
\newacronym{dnn}{DNN}{deep neural network}
\newacronym{doa}{DOA}{direction-of-arrival}
\newacronym{dp}{DP}{differencial privacy}
\newacronym{dpd}{DPD}{digital pre-distortion}
\newacronym{dpdk}{DPDK}{Data Plane Development Kit}
\newacronym{dram}{DRAM}{dynamic random-access memory}
\newacronym{drcs}{$\Delta$RCS}{differential-radar cross section}
\newacronym{drx}{DRX}{Discontinuous Reception Mode}
\newacronym{dsb}{DSB}{double-sideband}
\newacronym{dsl}{DSL}{digital subscriber line}
\newacronym{dsp}{DSP}{digital signal processing}
\newacronym{dss}{DSS}{Dataset Storage Standard}
\newacronym{du}{DU}{Distributed Unit}
\newacronym{duc}{DUC}{digital up-converter}
\newacronym{dvb}{DVB}{Digital Video Broadcasting}
\newacronym{e2e}{E2E}{end-to-end}
\newacronym{easa}{EASA}{European Union Aviation Safety Agency}
\newacronym{ebg}{EBG}{electromagnetic bandgap}
\newacronym{ebw}{EBW}{excess bandwidth}
\newacronym{ec}{EC}{European Commission}
\newacronym{ecc}{ECC}{elliptic curve cryptography}
\newacronym{ecdf}{eCDF}{empirical cumulative distribution function}
\newacronym{ecdlp}{ECDLP}{elliptic curve discrete logarithm problem}
\newacronym{ecsp}{ECSP}{edge computing service point}
\newacronym{edlc}{EDLC}{electrostatic double-layer capacitors}
\newacronym{edrx}{eDRX}{Extended Discontinuous Reception Mode}
\newacronym{ee}{EE}{energy efficiency}
\newacronym{egprs}{EGPRS}{Enhanced Data Rates for GSM Evolution}
\newacronym{eh}{EH}{energy harvesting}
\newacronym{eirp}{EIRP}{equivalent isotropically radiated power}
\newacronym{em}{EM}{electromagnetic}
\newacronym{embb}{eMBB}{enhanced Mobile Broadband}
\newacronym{en}{EN}{energy neutral}
\newacronym{end}{END}{energy-neutral device}
\newacronym{enob}{ENOB}{effective number of bits}
\newacronym{eol}{EoL}{end of life}
\newacronym{ep}{EP}{energy profiler}
\newacronym{epd}{EPD}{electronic paper display}
\newacronym{epu}{EPU}{edge processing unit}
\newacronym{er}{ER}{Energy Receiver}
\newacronym{erp}{ERP}{effective radiation power}
\newacronym[plural=ESCs,firstplural=electronic speed controllers (ESCs)]{esc}{ESC}{electronic speed control}
\newacronym{esd}{ESD}{electrostatic discharge}
\newacronym{esl}{ESL}{electronic shelf label}
\newacronym{esr}{ESR}{equivalent series resistance}
\newacronym{et}{ET}{Energy Transmitter}
\newacronym{etsi}{ETSI}{European Telecommunications Standards Institute}
\newacronym{evd}{EVD}{eigenvalue decomposition}
\newacronym{evm}{EVM}{error vector magnitude}
\newacronym{ewlb}{eWLB}{Embedded Wafer Level Ball Grid Array}
\newacronym{fa}{FA}{federation anchor}
\newacronym{fair}{FAIR}{Findability, Accessibility, Interoperability, and Reuse of digital assets}
\newacronym{fcf}{FCF}{frequency correlation function}
\newacronym{fd}{FD}{front-haul distance}
\newacronym{fdd}{FDD}{frequency-division duplexing}
\newacronym{fde}{FDE}{frequency domain equalizer}
\newacronym{fdm}{FDM}{frequency-division multiplexing}
\newacronym{fdma}{FDMA}{frequency division multiple access}
\newacronym{fdss}{FDSS}{frequency-domain spectral shaping}
\newacronym{fem}{FEM}{finite element analysis}
\newacronym{fembb}{feMBB}{further enhanced mobile broadband}
\newacronym{fft}{FFT}{fast Fourier transform}
\newacronym{fh}{FH}{fronthaul}
\newacronym{fhss}{FHSS}{frequency hopping spread spectrum}
\newacronym{fifo}{FIFO}{First In, First Out}
\newacronym{fim}{FIM}{Fisher information matrix}
\newacronym{fits}{FITS}{Flexible Image Transport System}
\newacronym{fl}{FL}{federated learning}
\newacronym{fom}{FoM}{figure of merit}
\newacronym{fov}{FOV}{field of view}
\newacronym{fpga}{FPGA}{field-programmable gate array}
\newacronym{fr1}{FR1}{frequency range 1}
\newacronym{fr2}{FR2}{frequency range 2}
\newacronym{fram}{FRAM}{Ferroelectric Random Access Memory}
\newacronym{fsk}{FSK}{frequency shift keying}
\newacronym{fspl}{FSPL}{free space path loss}
\newacronym{fss}{FSS}{frequency selective surface}
\newacronym{gb}{GB}{grant-based}
\newacronym{gdpr}{GDPR}{general data protection regulation}
\newacronym{gf}{GF}{grant-free}
\newacronym{gmsk}{GMSK}{Gaussian minimum-shift keying}
\newacronym{gnb}{gNB}{Next Generation Node B}
\newacronym{gni}{GNI}{gross national income}
\newacronym{gnn}{GNN}{graph neural network}
\newacronym{gnss}{GNSS}{global navigation satellite system}
\newacronym{gpclk}{GPCLK}{general purpose clock}
\newacronym{gpio}{GPIO}{General-Purpose Input/Output}
\newacronym{gpl}{GPL}{GNU General Public License}
\newacronym{gprs}{GPRS}{General Packet Radio Services}
\newacronym{gps}{GPS}{Global Positioning System}
\newacronym{gpu}{GPU}{graphical processing unit}
\newacronym{grc}{GRC}{GNU Radio Companion}
\newacronym{gru}{GRU}{gated recurrent unit}
\newacronym{gscm}{GSCM}{geometry‐based stochastic model}
\newacronym{gsm}{GSM}{Global System for Mobile Communications}  %
\newacronym{gspm}{GSpM}{Generalized spatial modulation}
\newacronym{gwp}{GWP}{Global Warming Potential}
\newacronym{harq}{HARQ}{hybrid automatic repeat request}
\newacronym{hat}{HAT}{hardware attached on top}
\newacronym{hcs}{HCS}{human-centric services}
\newacronym{hdf5}{HDF5}{Hierarchical Data Format version 5}
\newacronym{hfss}{HFSS}{High Frequency Simulator Software}
\newacronym{hmd}{HMD}{head-mounted display}
\newacronym{hpbm}{HPBM}{half power beam width}
\newacronym{HyMPRo}{HyMPRo}{Hybrid Multi-Path Routing algorithm}
\newacronym{i.i.d.}{i.i.d.}{independent and identically distributed}
\newacronym{i2c}{I2C}{Inter-Integrated Circuit}
\newacronym{iaq}{IAQ}{Indoor Air Quality}
\newacronym{ib}{IB}{in-band}
\newacronym{ibbc}{IBBC}{inter-band beam configuration}
\newacronym{ibo}{IBO}{input back-off}
\newacronym{ic}{IC}{integrated circuit}
\newacronym{iccs}{ICCS}{Ilmsens correlative channel sounder}
\newacronym{ici}{ICI}{intercarrier interference}
\newacronym{icnirp}{ICNIRP}{International Commission on Non-Ionizing Radiation Protection}
\newacronym{id}{ID}{information decoding}
\newacronym{idft}{IDFT}{inverse discrete Fourier transform}
\newacronym{idxm}{IDXM}{index modulation}
\newacronym{if}{IF}{intermediate-frequency}
\newacronym{ifft}{IFFT}{inverse fast-Fourier-transform}
\newacronym{iid}{i.i.d.}{independently and identically distributed}
\newacronym{iis}{IIS}{integrated information system}
\newacronym{im}{IM}{intermodulation}
\newacronym{imd}{IMD}{intermodulation distortion}
\newacronym{imu}{IMU}{inertial measurement unit}
\newacronym{inh}{InH}{indoor hotspot office}
\newacronym{io}{IO}{input/output}
\newacronym{ioe}{IoE}{Internet of Everything}
\newacronym{iot}{IoT}{Internet of Things}
\newacronym{ipt}{IPT}{inductive power transfer}
\newacronym{ipy}{IPY}{Interventions per Year}
\newacronym{iq}{IQ}{in-phase and quadrature}
\newacronym{iqi}{IQI}{IQ imbalance}
\newacronym{ir}{IR}{infrared}
\newacronym{isi}{ISI}{intersymbol interference}
\newacronym{ism}{ISM}{industrial, scientific and medical}
\newacronym{isp}{ISP}{internet service provider}
\newacronym{itu}{ITU}{International Telecommunication Union}
\newacronym{jesd}{JESD}{Joint Electron Devices Engineering Council}
\newacronym{jfet}{JFET}{junction field effect transistor}
\newacronym{kpi}{KPI}{key performance indicator}
\newacronym{ktofdm}{KT-DFT-s-OFDM}{known-tail-DFT-s-OFDM}
\newacronym{kvi}{KVI}{key value indicator}
\newacronym{larva}{LARVA}{LARge Virtual Array}
\newacronym{lca}{LCA}{life cycle assessment}
\newacronym{lco}{LCO}{lithium cobalt oxide}
\newacronym{ldo}{LDO}{Low-dropout voltage regulator}
\newacronym{ldpc}{LDPC}{low-density parity-check}
\newacronym{led}{LED}{Light Emitting Diode}
\newacronym{less}{LESS}{Low Energy Scheduler Solution}
\newacronym{lfp}{LFP}{lithium iron phosphate}
\newacronym{lib}{LIB}{Lithium-Ion Battery}
\newacronym{lic}{LIC}{lithium-ion capacitor}
\newacronym{lid}{LID}{Lithium Iron Disulfide}
\newacronym{lidar}{LiDAR}{light detection and ranging}
\newacronym{liion}{Li-ion}{lithium-ion}
\newacronym{lipo}{LiPo}{lithium polymer}
\newacronym{lis}{LIS}{large intelligent surface}
\newacronym{llh}{LLH}{log-likelihood}
\newacronym{lls}{LLS}{link-level simulation}
\newacronym{lmd}{LMD}{Lithium Manganese Dioxide}
\newacronym{lmmse}{LMMSE}{least minimum mean square error}
\newacronym{lmo}{LMO}{lithium ion manganese oxide}
\newacronym{lna}{LNA}{low-noise amplifier}
\newacronym{lo}{LO}{local oscillator}
\newacronym{lora}{LoRa}{long range}
\newacronym{lorawan}{LoRaWAN}{long-range wide-area network}
\newacronym{los}{LoS}{line-of-sight}
\newacronym{lp}{LP}{linear programming}
\newacronym{lpf}{LPF}{low-pass filter}
\newacronym{lpt}{LPT}{laser power transfer}
\newacronym{lpwa}{LPWA}{Low Power Wide Area}
\newacronym{lpwan}{LPWAN}{low-power wide-area network}
\newacronym{lpwans}{LPWANs}{Low-Power Wide-Area Networks}
\newacronym{lqi}{LQI}{link quality indicator}
\newacronym{lrelu}{LReLU}{leaky rectified linear unit}
\newacronym{lrt}{LRT}{likelihood-ratio test}
\newacronym{ls}{LS}{least squares}
\newacronym{lsa}{LSA}{large synthetic array}
\newacronym{lsf}{LSF}{large-scale fading}
\newacronym{lsfc}{LSFC}{large-scale fading component}
\newacronym{lstm}{LSTM}{Long Short-Term Memory}
\newacronym{ltc}{LTC}{lithium thionyl chloride}
\newacronym{lte}{LTE}{Long Term Evolution}
\newacronym{lti}{LTI}{linear time-invariant}
\newacronym{lto}{LTO}{lithium titanate}
\newacronym{lusta}{LUSTA 5G }{Logistique mUltimodale Sécuritaire Téléopérée \& Autonome 5G}
\newacronym{m2m}{M2M}{machine to machine}
\newacronym{mac}{MAC}{Medium Access Control}
\newacronym{mate}{MATE}{millimeter-wave MIMO testbed}
\newacronym{mc}{MC}{Monte Carlo}
\newacronym{mcl}{MCL}{Maximum Coupling Loss}
\newacronym{mcs}{MCS}{modulation and coding scheme}
\newacronym{mcu}{MCU}{microcontroller unit}
\newacronym{mec}{MEC}{multi-access edge computing}
\newacronym{mems}{MEMS}{micro-electromechanical systems}
\newacronym{mf}{MF}{matched filter}
\newacronym{mimo}{MIMO}{multiple-input multiple-output}
\newacronym{miso}{MISO}{multiple-input single-output}
\newacronym{ml}{ML}{machine learning}
\newacronym{mle}{MLE}{maximum likelihood estimation}
\newacronym{mlp}{MLP}{multilayer perceptron}
\newacronym{mmic}{MMIC}{monolithic microwave integrated circuit}
\newacronym{mmimo}{mMIMO}{massive MIMO}
\newacronym{mmse}{MMSE}{minimum mean square error}
\newacronym{mmtc}{mMTC}{massive machine-typed communication}
\newacronym{mmwave}{mmWave}{millimeter wave}
\newacronym{mn}{MN}{matching network}
\newacronym{mosfet}{MOSFET}{metal-oxide semiconductor field effect transistor}
\newacronym{mpc}{MPC}{multipath component}
\newacronym{mppt}{MPPT}{maximum power point tracking}
\newacronym{mr}{MR}{maximum ratio}
\newacronym{mrc}{MRC}{maximum ratio combining}
\newacronym{mrc_em}{MRC}{maximum ratio combining}
\newacronym{mrc_EM}{MRC}{Magnetic Resonance Coupling}
\newacronym{mrt}{MRT}{maximum ratio transmission}
\newacronym{mse}{MSE}{mean square error}
\newacronym{msk}{MSK}{Minimum-Shift Keying}
\newacronym{mtc}{MTC}{Machine-Type Communication}
\newacronym{mulaw}{\(\mu\)--law}{\(\mu\)--Law}
\newacronym{multi-rat}{Multi-RAT}{multiple radio access technology}
\newacronym{multirat}{Multi-RAT}{Multiple Radio Access Technology}
\newacronym{music}{MUSIC}{MUltiple SIgnal Classification}
\newacronym{navauwall}{NAVAUWALL}{AUtomated NAVigation in WALLonia}
\newacronym{nb}{NB}{narrowband}
\newacronym{nbiot}{NB-IoT}{narrowband IoT}
\newacronym{nca}{NCA}{nickel cobalt aluminum}
\newacronym{netcdf}{NetCDF}{Network Common Data Form}
\newacronym{nf}{NF}{noise figure}
\newacronym{nfc}{NFC}{near-field communication}
\newacronym{nfv}{NFV}{network function virtualization}
\newacronym{ngmn}{NGMN}{Next Generation Mobile Networks }
\newacronym{ni}{NI}{National Instruments}
\newacronym{nicd}{NiCd}{nikkel cadmium}
\newacronym{nimh}{NiMH}{nikkel metal hydride}
\newacronym{nlos}{NLoS}{non-line-of-sight}
\newacronym{nmc}{NMC}{nickel manganese cobalt}
\newacronym{nmos}{nMOS}{n-channel metal-oxide semiconductor}
\newacronym{nn}{NN}{neural network}
\newacronym{nnls}{NNLS}{non-negative least squares}
\newacronym{noma}{NOMA}{non-orthogonal multiple access}
\newacronym{np}{NP}{Neyman-Pearson}
\newacronym{npbch}{NPBCH}{Narrowband Physical Broadcast Channel}
\newacronym{npss}{NPSS}{Narrow Band Primay Synchronization Signal}
\newacronym{nr}{NR}{New Radio}
\newacronym{nrs}{NRS}{Narrow Band Reference Signal}
\newacronym{nsss}{NSSS}{Narrowband Secondary Synchronization Signal}
\newacronym{ntp}{NTP}{network time protocol}
\newacronym{oai}{OAI}{OpenAirInterface} %
\newacronym{obw}{OBW}{occupied bandwidth}
\newacronym{ofdm}{OFDM}{orthogonal frequency-division multiplexing}
\newacronym{ofdma}{OFDMA}{orthogonal frequency-division multiple access}
\newacronym{ofdmim}{OFDM-IM}{OFDM with index modulation}
\newacronym{olos}{OLoS}{obstructed-line-of-sight}
\newacronym{oma}{OMA}{orthogonal multiple access}
\newacronym{oob}{OOB}{out-of-band}
\newacronym{ook}{OOK}{on-off keying}
\newacronym{opbo}{OPBO}{output power backoff}
\newacronym{oran}{O-RAN}{open radio-access network}
\newacronym{os}{OS}{operating system}
\newacronym{ota}{OTA}{over-the-air}
\newacronym{otaa}{OTAA}{over-the-air authentication}
\newacronym{p1}{P1}{Phase 1}
\newacronym{p2}{P2}{Phase 2}
\newacronym{p2p}{P2P}{point-to-point}
\newacronym{pa}{PA}{power amplifier}
\newacronym{pae}{PAE}{power-added efficiency}
\newacronym{pam}{PAM}{pulse amplitude modulation}
\newacronym{pana}{PanA}{Panel A}
\newacronym{panb}{PanB}{Panel B}
\newacronym{papr}{PAPR}{peak-to-average power ratio}
\newacronym{pc}{PC}{pilot count}
\newacronym{pcb}{PCB}{printed circuit board}
\newacronym{pcg}{PCG}{power consumption gain}
\newacronym{pcie}{PCIe}{Peripheral Component Interconnect Express}
\newacronym{pcsi}{PCSI}{perfect channel state information}
\newacronym{pd}{PD}{powered device}
\newacronym{pdcch}{PDCCH}{physical downlink control channel}
\newacronym{pdf}{PDF}{probability density function}
\newacronym{pdp}{PDP}{power delay profile}
\newacronym{pdsch}{PDSCH}{physical downlink shared channel}
\newacronym{pe}{PE}{processing element}
\newacronym{peb}{PEB}{positioning error bound}
\newacronym{per}{PER}{packet error rate}
\newacronym{pet}{PET}{privacy enhancing technology}
\newacronym{pg}{PG}{path gain}
\newacronym{pgd}{PGD}{proximal gradient descent}
\newacronym{phy}{PHY}{physical}
\newacronym{pki}{PKI}{public key infrastucture}
\newacronym{pl}{PL}{path loss}
\newacronym{pla}{PLA}{physically large array}
\newacronym{pll}{PLL}{phase-locked loop}
\newacronym[plural=PMs,firstplural=person months (PMs)]{pm}{PM}{person month}
\newacronym{pmf}{PMF}{polymer microwave fiber}
\newacronym{pmu}{PMU}{power management unit}
\newacronym{pn}{PN}{pseudo-noise}
\newacronym{po}{PO}{phase offset}
\newacronym{poc}{PoC}{proof of concept}
\newacronym{poe}{PoE}{power-over-Ethernet}
\newacronym{pps}{1PPS}{pulse per second}
\newacronym{pr}{PR}{phase reversal}
\newacronym{prb}{PRB}{Physical Resource Block}
\newacronym{prbs}{PRBs}{Physical Resource Blocks}
\newacronym{prs}{PRS}{Peripheral Reflex System}
\newacronym{ps}{PS}{Processing System}
\newacronym{psd}{PSD}{power spectral density}
\newacronym{pse}{PSE}{power sourcing equipment}
\newacronym{psk}{PSK}{phase shift keying}
\newacronym{psm}{PSM}{power saving mode}
\newacronym{pss}{PSS}{primary synchronisation signal}
\newacronym{ptp}{PTP}{precision-time protocol}
\newacronym{ptrs}{PTRS}{Phase-Tracking Reference Signals}
\newacronym{ptw}{PTW}{paging time window}
\newacronym{pv}{PV}{photovoltaic}
\newacronym{pw}{PW}{planar wavefront}
\newacronym{pwm}{PWM}{pulse width modulation}
\newacronym{qam}{QAM}{quadrature amplitude modulation}
\newacronym{qos}{QoS}{quality-of-service}
\newacronym{qpsk}{QPSK}{quadrature phase-shift keying}
\newacronym{qrrls}{QR-RLS}{QR decomposition based recursive least squares}
\newacronym{quadriga}{QuaDRiGa}{QUAsi Deterministic RadIo channel GenerAtor}
\newacronym{ra}{RA}{Random Access}
\newacronym{ram}{RAM}{random-access memory}
\newacronym{ran}{RAN}{radio access network}
\newacronym{rps}{RPS}{Random-Phase Sweeping}
\newacronym{rar}{RAR}{Random Access Response}
\newacronym{rat}{RAT}{radio access technology}
\newacronym{rb}{Rb}{Rubidium}
\newacronym{rbs}{RBS}{radio base station}
\newacronym{rbw}{RBW}{resolution bandwidth}
\newacronym{rc}{RC}{raised-cosine}
\newacronym{rcs}{RCS}{radar cross section}
\newacronym{rdl}{RDL}{redistribution layer}
\newacronym{re}{RE}{radio element}
\newacronym{relu}{ReLU}{rectified linear unit}
\newacronym{rf}{RF}{radio frequency}
\newacronym{rfeh}{RFEH}{radio frequency energy harvesting}
\newacronym{rfic}{RFIC}{radio-frequency integrated circuit}
\newacronym{rfid}{RFID}{radio frequency identification}
\newacronym{rfpt}{RFPT}{radio frequency power transfer}
\newacronym{rfsoc}{RFSoC}{Radio Frequency System-on-Chip}
\newacronym{rir}{RIR}{room impulse response}
\newacronym{ris}{RIS}{reflective intelligent surface}%
\newacronym{rllmtc}{RLLMTC}{reliable low latency machine type communication}
\newacronym{rls}{RLS}{recursive least squares}
\newacronym{rms}{RMS}{root-mean-square}
\newacronym{rmse}{RMSE}{root-mean-square error}
\newacronym{rmt}{RMT}{random matrix theory}
\newacronym{rof}{RoF}{radio-over-fiber}
\newacronym{ros}{ROS}{robot operating system}
\newacronym{rpi}{RPi}{Raspberry Pi}
\newacronym{rrc}{RRC}{Radio Resource Connection}
\newacronym{rreq}{RREQ}{route request packet}
\newacronym{rrh}{RRH}{remote radio head}
\newacronym{rsrp}{RSRP}{Reference Signals Received Power}
\newacronym{rsrq}{RSRQ}{Reference Signal Received Quality}
\newacronym{rss}{RSS}{received signal strength}
\newacronym{rssi}{RSSI}{received signal strength indicator}
\newacronym{rtc}{RTC}{real time clock}
\newacronym{rtf}{RTF}{reader talks first}
\newacronym{rtk}{RTK}{real time kinematics}
\newacronym{rts}{RTS}{ray tracing simulator}
\newacronym{ru}{RU}{Radio Unit}
\newacronym{rv}{RV}{random variable}
\newacronym{rw}{RW}{RadioWeaves}
\newacronym{rx}{RX}{receiver}
\newacronym{rzf}{RZF}{regularized zero forcing}
\newacronym{s-parameter}{S-parameter}{scattering parameter}
\newacronym{sa}{SA}{synchronization anchor}
\newacronym{s-a}{SA}{Service \& System Aspects}
\newacronym{sa5}{SA}{Stand Alone}
\newacronym{sar}{SAR}{specific absorption rate}
\newacronym{sbl}{SBL}{sparse Bayesian learning}
\newacronym{sc}{SC}{single carrier}
\newacronym{scfde}{SC-FDE}{single-carrier modulation with frequency-domain-equalization}
\newacronym{scfdma}{SCFDMA}{single-carrier frequency division multiple access}
\newacronym{scs}{SCS}{sub-carrier spacing}
\newacronym{sdg}{SDG}{Sustainable Development Goal}
\newacronym{sdm}{SDM}{sigma-delta modulator}
\newacronym{sdma}{SDMA}{spatial-division multiple access}
\newacronym{sdn}{SDN}{software-defined network}
\newacronym{sdof}{SDoF}{sigma-delta over fiber}
\newacronym{sdr}{SDR}{software-defined radio}
\newacronym{se}{SE}{spectral efficiency}
\newacronym{sei}{SEI}{specific emitter identification}
\newacronym{ser}{SER}{symbol-error rate}
\newacronym{sf}{SF}{spreading factor}
\newacronym{sfn}{SFN}{single frequency network}
\newacronym{sfp}{SFP}{small form-factor pluggable}
\newacronym{sha}{SHA}{Secure Hash Algorithm}
\newacronym{SigMF}{SigMF}{Signal Metadata Format}
\newacronym{simo}{SIMO}{single-input multiple-output}
\newacronym{sinr}{SINR}{signal-to-interference-plus-noise ratio}
\newacronym{siso}{SISO}{single-input single-output}
\newacronym{slam}{SLAM}{simultaneous localization and mapping}
\newacronym{slc}{SLC}{spatial leakage suppression}
\newacronym{slerp}{SLERP}{spherical linear interpolation}
\newacronym{sma}{SMA}{SubMiniature version A}
\newacronym{smc}{SMC}{specular multipath component}
\newacronym{smps}{SMPS}{switched mode power supply}
\newacronym{sndr}{SNDR}{signal-to-noise-and-distortion ratio}
\newacronym{snidr}{SNIDR}{signal-to-noise-and-interference-and-distortion ratio}
\newacronym{snir}{SNIR}{signal-to-interference-plus-noise ratio}
\newacronym{snr}{SNR}{signal-to-noise ratio}
\newacronym{soc}{SoC}{state of charge}
\newacronym{SoC}{SOC}{System on Chip}
\newacronym{sp}{SP}{service point}
\newacronym{spdt}{SPDT}{single pole double throw}
\newacronym{spi}{SPI}{Serial Peripheral Interface}
\newacronym{spst}{SPST}{single pole single throw}
\newacronym{sram}{SRAM}{static random-access memory}
\newacronym{srd}{SRD}{short-range device}
\newacronym{srls}{SRLS}{standard recursive least squares}
\newacronym{srs}{SRS}{Sounding Reference Signal}
\newacronym{ssb}{SSB}{synchronisation signal block}
\newacronym{ssd}{SSD}{solid state drive}
\newacronym{ssq}{SSQ}{simulator sickness questionnaire}
\newacronym{steam}{STEAM}{science, technology, engineering, the arts, and mathematics}
\newacronym{svd}{SVD}{singular value decomposition}
\newacronym{sw}{SW}{spherical wavefront}
\newacronym{swipt}{SWIPT}{simultaneous wireless information and power transfer}
\newacronym{synce}{SyncE}{Synchronous Ethernet}
\newacronym{ta}{TA}{timing advance}
\newacronym{tau}{TAU}{tracking area update}
\newacronym{tcer}{TCER}{transported to consumed energy ratio}
\newacronym{tcp}{TCP}{Transmission Control Protocol}
\newacronym{tcxo}{TCXO}{temperature compensated crystal oscillator}
\newacronym{tdce}{TD-CE}{time-domain compression and expansion}
\newacronym{tdd}{TDD}{time division duplexing}
\newacronym{tdma}{TDMA}{time division-multiple access}
\newacronym{tdoa}{TDOA}{time-difference-of-arrival}
\newacronym{thz}{THz}{Terahertz}
\newacronym{tl}{TL}{transfer learning}
\newacronym{to}{TO}{timing offset}
\newacronym{toa}{TOA}{time-of-arrival}
\newacronym{tof}{ToF}{time-of-flight}
\newacronym{tosm}{TOSM}{through-open-short-match}
\newacronym{tpms}{TPMS}{Tire-Pressure Monitoring System}
\newacronym{trl}{TRL}{technology readyness level}
\newacronym{trp}{TRP}{Transmission Reception Point}
\newacronym{tsn}{TSN}{time-sensitive networking}
\newacronym{ttf}{TTF}{tag talks first}
\newacronym{ttff}{TTFF}{Time To First Fix}
\newacronym{tti}{TTI}{transmission time interval}
\newacronym{ttm}{TTM}{time to market}
\newacronym{ttn}{TTN}{The Things Network}
\newacronym{tx}{TX}{transmitter}
\newacronym{uart}{UART}{Universal Asynchronous Receiver/Transmitter}
\newacronym{uav}{UAV}{unmanned aerial vehicle}
\newacronym{uc}{UC}{use case}
\newacronym{ucie}{UCIe}{Universal Chiplet Interconnect Express}
\newacronym{udp}{UDP}{User Datagram Protocol}
\newacronym{ue}{UE}{user equipment}
\newacronym{ugv}{UGV}{unmanned ground vehicle}
\newacronym{uhd}{UHD}{USRP hardware driver}
\newacronym{uhf}{UHF}{ultra-high frequency}
\newacronym{ul}{UL}{uplink}
\newacronym{ula}{ULA}{uniform linear array}
\newacronym{uMIMO}{$\mu$-MIMO}{ultra-massive Multiple-Input Multiple-Output}
\newacronym{ummtc}{umMTC}{ultra massive machine type communication}
\newacronym{un}{UN}{United Nations}
\newacronym{unow}{uNOW}{unified non-orthogonal waveform}
\newacronym{upa}{UPA}{uniform planar array}
\newacronym{ura}{URA}{uniform rectangular array}
\newacronym{urllc}{URLLC}{ultra-reliable low-latency communications}
\newacronym{usrp}{USRP}{universal software radio peripheral}
\newacronym{uv}{UV}{unmanned vehicle}
\newacronym{uw}{UW}{unique word}
\newacronym{uwb}{UWB}{ultrawideband}
\newacronym{uwofdm}{UW-DFT-s-OFDM}{unique word DFT-s-OFDM}
\newacronym{v2v}{V2V}{vehicle-to-vehicle}
\newacronym{vco}{VCO}{voltage-controlled oscillator}
\newacronym{vep}{VEP}{virtual edge platform}
\newacronym{vlc}{VLC}{visible light communication}
\newacronym{vlp}{VLP}{visible light positioning}
\newacronym{vna}{VNA}{vector network analyzer}
\newacronym{voc}{VOC}{Voltatile Organic Compound}
\newacronym{votable}{VOTable}{Virtual Observatory Table}
\newacronym{vr}{VR}{virtual reality}
\newacronym{vuca}{VUCA}{volatile, uncertain, complex and ambiguous}
\newacronym{wb}{WB}{wideband}
\newacronym{wban}{WBAN}{wireless body area network}
\newacronym{wd}{WD}{Wireless distance}
\newacronym{wimax}{WiMAX}{Worldwide Interoperability for Microwave Access}
\newacronym{wlan}{WLAN}{wireless LAN}
\newacronym{wmmse}{WMMSE}{weighted minimum mean-square error}
\newacronym[plural=WPs,firstplural=work packages (WPs)]{wp}{WP}{work package}
\newacronym{wpt}{WPT}{wireless power transfer}
\newacronym{wr}{WR}{White Rabbit}
\newacronym{wrsn}{WRSN}{wireless rechargeable sensor network}
\newacronym{wsn}{WSN}{wireless sensor network}
\newacronym{xets}{XETS}{cross exponentially tapered slot}
\newacronym{xlmimo}{XL-MIMO}{extremely large-scale MIMO}
\newacronym{xr}{XR}{extended reality}
\newacronym{z3ro}{Z3RO}{zero 3\textsuperscript{rd} order distortion}
\newacronym{zf}{ZF}{zero-forcing}
\newacronym{zmcscg}{ZMCSCG}{zero mean circularly symmetric complex Gaussian}
\newacronym{zmq}{ZMQ}{ZeroMQ}
\newacronym{ztofdm}{ZT-DFT-s-OFDM}{zero-tail DFT-s-OFDM}

\glsdisablehyper

\usepackage[capitalise]{cleveref}

\usepackage[backend=biber, style=ieee, maxnames=2, minnames=1, doi=false, url=false, eprint=false, isbn=false]{biblatex}
\AtBeginBibliography{\footnotesize}

\begin{document}

\title{From Learning to Over-the-Air Validation of Nonlinear Precoding for Cell-Free Massive MIMO with Low-Resolution DACs}

\author{
    \IEEEauthorblockN{Tianzheng Miao\orcidlink{0009-0006-3344-7222}, Thomas Feys\orcidlink{0000-0002-5369-4670}, Md Arifur Rahman\orcidlink{0000-0003-3861-9290}, François Rottenberg\orcidlink{0000-0002-2150-8511}}
    
    \thanks{
      This work has received funding from the European Union's Horizon 2022 research and innovation program under Grant Agreement No 101120332 (EMPOWER-6G project).
      T. Miao and M. A. Rahman are with Research and Innovation Department, IS-Wireless, Piaseczno, Poland (e-mail: \{t.miao, a.rahman\}@is-wireless.com). T. Miao, T. Feys, and F. Rottenberg are with ESAT-DRAMCO, KU Leuven, Ghent, Belgium (e-mail: \{tianzheng.miao, francois.rottenberg\}@kuleuven.be, thomas.feys@exail.com).
    }
}

\maketitle
\begin{abstract}
Low-resolution \glspl{dac} reduce the power consumption and fronthaul load of cell-free massive MIMO systems. However, their coarse quantization of the linear precoder output causes nonlinear distortion that reduces the downlink sum rate. To mitigate this distortion, we propose a \gls{gnn}-based precoder that maps the channel and current symbol vector to quantized in-phase and quadrature (I/Q) levels for all \glspl{ap} in a single forward pass. The \gls{gnn} is trained to maximize the sum rate estimated from multiple symbol vectors for each channel realization. Log-magnitude and phase edge features accommodate widely varying link strengths while preserving phase information for weak links. Simulations at the training \gls{snr} of {\(20\)}~dB show that the \gls{gnn} improves the mean sum rate by {\(25\%\)}--{\(152\%\)} over quantized \gls{wmmse} and outperforms an iterative symbol-level precoder in most 2- and 3-bit configurations. We present the first over-the-air validation of such a learned precoder on a 140-node distributed testbed for single- and multi-user transmission. The measurements show that the \gls{gnn} improves the mean sum rate by $5\%$--$72\%$ over quantized \gls{wmmse}. With 2-bit \glspl{dac}, it outperforms 3-bit quantized \gls{wmmse} and the 3-bit symbol-level precoder while reducing the fronthaul payload by $33\%$.
\end{abstract}


\glsresetall
\section{Introduction}
\label{sec:introduction}

\subsection{Background and Motivation}

\Gls{cfmmimo} coordinates geographically distributed \glspl{ap} to jointly serve users over the same time--frequency resources~\cite{ngo2017cellfree,ref2}. Scaling this architecture to a larger number of \glspl{ap} increases both the number of \gls{rf} chains and the associated fronthaul traffic~\cite{ngo2024ultradense}. To alleviate the hardware and fronthaul burdens associated with scaling, low-resolution \glspl{dac} mitigate both costs by reducing the hardware complexity and power consumption of each transmit chain~\cite{jacobsson2017,feys2025} and by letting the fronthaul carry only discrete level indices~\cite{aabel2024testbed}. These benefits come at the price of coarse quantization, which the precoder must account for.

Downlink precoding and power allocation in \gls{cfmmimo} have been studied extensively, including learning-based designs~\cite{ref2,mishra2024gnn,tung2025distributed,miao2025realcsi}. Much of this work assumes ideal transmit hardware and formulates linear precoding as the design of a continuous-valued precoding matrix. This assumption becomes restrictive in large-scale deployments that rely on low-cost transmit components, which can exhibit more pronounced amplifier nonlinearities, phase noise, and quantization errors~\cite{bjornson2014nonideal,demir2026ce}. A common hardware-impairment model represents these effects as additive, signal-independent distortion with independent terms across antennas. Under this model, the distortion combines incoherently at the users, limiting its impact in large arrays~\cite{bjornson2014nonideal}. Coarse \gls{dac} quantization introduces input-dependent distortion and restricts the transmit signal on each antenna to a finite I/Q alphabet. Jointly selecting the transmitted I/Q levels across antennas therefore leads to a discrete symbol-level precoding problem.

The quantization distortion is generally correlated across antennas, particularly with few users and few bits~\cite{jacobsson2017,jacobsson2019ofdm,feys2025}, so whether its contributions from different \glspl{ap} add up or cancel at the users depends on the levels of all \glspl{ap}. A nonlinear precoder can therefore reduce the distortion at the users by selecting these levels jointly. In \gls{cfmmimo}, however, this cancellation relies on the coherent superposition of signals from geographically separated radios, which residual phase misalignment, amplitude errors, and \gls{csi} errors can disturb~\cite{rogalin2014sync,ngo2026phasecalibration}. It is therefore unclear whether the gains over quantized linear precoding that joint level selection achieves in simulation carry over to real distributed hardware. This paper designs such a precoder for \gls{cfmmimo} and validates it over the air.

\subsection{Related Work and Remaining Challenges}

Precoding with low-resolution \glspl{dac} has followed two approaches, which differ in whether the levels of all antennas are selected jointly. Quantized linear precoding computes a linear precoder, typically designed for ideal \glspl{dac}, and quantizes its output at each antenna. Its performance has been analyzed with Bussgang's theorem for co-located massive MIMO~\cite{saxena2017onebit,jacobsson2017,jacobsson2019ofdm}. In fronthaul-constrained cell-free networks, a linear precoder and the bit allocation for its quantized coefficients have been optimized together~\cite{demir2026fronthaul}. In both cases, the precoder itself remains linear and cannot select the levels of different antennas jointly to reduce the distortion at the users. Symbol-level precoding instead chooses the transmit levels for each symbol vector. For co-located massive MIMO, 1-bit precoders have been developed based on convex relaxation~\cite{jacobsson2017} and constructive interference~\cite{li2018symbolscaling}. Further studies have investigated the asymptotic performance of 1-bit precoding~\cite{ma2025box,wu2026amp} and its extension to QAM signaling~\cite{sohrabi2018qam}. Iterative discrete estimation (IDE) accommodates arbitrary finite alphabets~\cite{wang2018ide} and has also been adopted as a benchmark for multi-bit precoding~\cite{wang2026isac}. For cell-free networks, 1-bit precoding with per-symbol antenna deactivation~\cite{gumusbuga2025green} and phase-quantized constant-envelope precoding with \gls{ap}-level power control~\cite{demir2026ce} have been proposed. Multivariate fronthaul quantization similarly quantizes the precoded samples of all \glspl{ap} jointly~\cite{park2025multivariate}. These methods select the levels jointly, but they typically minimize, iteratively for every symbol vector, the distance between the scaled noiseless received signal and the intended symbols. This distance is only a proxy for the sum rate, which depends on second-order statistics computed across transmit symbol vectors for a given channel realization and therefore cannot be optimized independently for each symbol vector. Moreover, their per-symbol iterations are inherently sequential, which makes real-time operation at the symbol rate challenging~\cite{he2020modeldriven}. The cell-free designs in are further restricted to 1-bit or phase-only alphabets~\cite{gumusbuga2025green,demir2026ce}.

Learning can replace per-symbol iterations by a trained mapping from the channel and symbols to the transmit levels. \Glspl{gnn} are particularly suited to learning such a mapping owing to their permutation equivariance, which ensures that relabeling the \glspl{ap} only reorders their transmit levels, as precoding requires. With \glspl{ap} and users as the nodes of a bipartite graph and the channel coefficients as edge features, shared message-passing operations ensure this equivariance. The number of trainable parameters depends on the depth and width of the \gls{gnn} but is independent of the numbers of \glspl{ap} and users~\cite{eisen2020regnn,shen2021gnn}. For finite alphabets, learned precoders have been obtained by unfolding iterative algorithms~\cite{he2020modeldriven} and by \glspl{gnn} that map the channel and symbols directly to discrete levels, from single-user 1-bit~\cite{feys2025icmlcn} to multi-user multi-bit massive MIMO with a self-supervised sum-rate objective~\cite{feys2025}. Bussgang-based \gls{gnn} training has also exploited \gls{pa} nonlinearity~\cite{alavicheh2026distortion}. These \glspl{gnn} target co-located arrays, whose antennas share the same large-scale fading and are assumed perfectly phase-aligned. They therefore do not face link magnitudes spanning orders of magnitude, under which features proportional to the channel suppress the phase of weak links. In the cell-free setting, \glspl{gnn} have been used to predict power-allocation coefficients~\cite{mishra2024gnn,tung2025distributed} or, in our earlier work, to design a linear precoding matrix~\cite{miao2025realcsi,miao2026testbed}. Both approaches retain a linear mapping from the data symbols to the transmit signal.

On the experimental side, prototypes have demonstrated coherent linear transmission after \gls{ota} reciprocity calibration with \gls{cots} radio units~\cite{ref4} and at \gls{mmwave} frequencies~\cite{jiang2026bidirectional}, and a 1-bit radio-over-fiber testbed has served two users by quantized linear precoding, namely \gls{zf} precoding followed by sigma-delta modulation at the central unit~\cite{aabel2024testbed}. Our earlier work fine-tuned a \gls{gnn} linear precoder with measured \gls{csi}~\cite{miao2025realcsi} and demonstrated single-user coherent power focusing on the testbed~\cite{ref5} with hardware-assisted phase calibration~\cite{miao2026testbed}. The finite-alphabet precoders reviewed above, in contrast, have been evaluated only in simulation with ideal transmitters. The gains of learned nonlinear precoders over quantized linear precoding thus still need to be validated experimentally under real conditions, including hardware and channel effects that the system model used for training does not fully capture.

\vspace{-0.3cm}
\subsection{Contributions and Paper Organization}
To address these limitations, we propose a learning-based framework for discrete nonlinear precoding and validate it through \gls{ota} experiments on a distributed testbed. The main contributions are as follows.

First, a nonlinear precoding framework is proposed that maps each symbol vector to the multi-bit I/Q levels of all \glspl{ap} in a \gls{cfmmimo} network with low-resolution \glspl{dac}. The map is optimized for a Bussgang-based sum rate over all symbol vectors of a channel, rather than for a per-symbol distance.

Second, to learn this map, a permutation-equivariant \gls{gnn} is designed whose phase and log-magnitude edge features preserve the phase of weak links despite \gls{ap}--\gls{ue} channel gains spanning orders of magnitude. A quantized linear reference serves as input, and a logit regularization prevents training from stalling at this reference.

Third, simulations show that, at the \gls{snr} used for training, the \gls{gnn} raises the mean sum rate by $25\%$--$152\%$ over quantized \gls{wmmse} and in most cases exceeds it even with one bit fewer. With 2- and 3-bit levels, it outperforms IDE except for 2-bit levels with six users.

Finally, we implement the proposed precoder on the indoor Techtile testbed~\cite{ref5} and conduct end-to-end \gls{ota} experiments for single- and multi-user transmission with emulated \mbox{1-,} \mbox{2-,} and \mbox{3-bit} \gls{dac} resolutions. To the best of our knowledge, this is the first end-to-end \gls{ota} validation of a learned finite-alphabet precoder on a distributed MIMO testbed. The \gls{gnn} is trained on simulated channels and uses measured \gls{csi} at inference time. Measurements at the \gls{ue} show that simulated ranking holds under real hardware impairments, with the 2-bit \gls{gnn} exceeding 3-bit quantized \gls{wmmse} and 3-bit IDE.

\crefrange{sec:tp_system_model}{sec:tp_baselines} present the system model, rate objective, proposed precoder, and baselines. \cref{sec:tp_complexity,sec:tp_results,sec:tp_ota} report computational requirements, numerical performance, and \gls{ota} validation, respectively. \cref{sec:tp_conclusion} concludes the paper.

\textit{Notation:} Boldface lowercase and uppercase letters denote vectors and matrices, respectively. The superscripts $(\cdot)^T$, $(\cdot)^*$, and $(\cdot)^H$ denote the transpose, complex conjugate, and conjugate transpose. $\Re\{\cdot\}$ and $\Im\{\cdot\}$ denote the real and imaginary parts, $\angle(\cdot)$ the phase of a complex number, and $j=\sqrt{-1}$. $|\cdot|$ is the magnitude of a scalar or the cardinality of a set, and $\|\cdot\|$ and $\|\cdot\|_F$ are the Euclidean and Frobenius norms. $\mathbf{I}_K$ is the $K\times K$ identity matrix, and $\mathcal{X}^M$ is the $M$-fold Cartesian product of a set $\mathcal{X}$. $\mathbb{E}\{\cdot\}$ denotes expectation, with a subscript indicating the averaged random variable where needed. $\mathcal{CN}(\mathbf{0},\mathbf{C})$ and $\mathcal{U}(0,1)$ denote the circularly symmetric complex Gaussian and uniform distributions. $\mathds{1}[\cdot]$ is the indicator function, $\log$ is the natural logarithm, and $\mathcal{O}(\cdot)$ denotes an asymptotic upper bound on computational complexity.

\section{System Model}
\label{sec:tp_system_model}

\begin{figure*}[htpb]
    \centering
    \includegraphics[width=\linewidth]{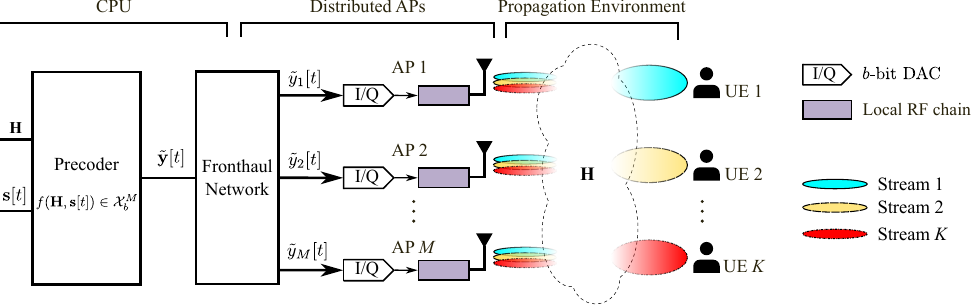}
    \caption{Downlink \gls{cfmmimo} system with single-antenna \glspl{ap} equipped with $b$-bit \glspl{dac}. Each \gls{dac} block represents the two \glspl{dac} of the I and Q branches.}
    \label{fig:system_model}
\end{figure*}

\subsection{Network and Channel Model}
\label{subsec:tp_channel_model}

\cref{fig:system_model} depicts a downlink Multi-user \gls{cfmmimo} system with $M$ geographically distributed \glspl{ap} jointly serving $K\le M$ single-antenna \glspl{ue}. The \gls{cpu} has full downlink \gls{csi}, and the fronthaul delivers each \gls{ap} its own samples. Each \gls{ap} has one antenna, a pair of $b$-bit \glspl{dac} for the in-phase (I) and quadrature (Q) branches, and a local \gls{rf} chain. Joint precoding controls the superposition of the \gls{ap} signals to deliver the intended stream to each \gls{ue} while limiting interference and distortion. The channel between \gls{ap}~$m$ and \gls{ue}~$k$ is $h_{mk}=\sqrt{\zeta_{mk}}\,g_{mk}$, where $g_{mk}\sim\mathcal{CN}(0,1)$ models Rayleigh fading and $\zeta_{mk}$ is the large-scale fading coefficient determined by path loss and shadowing. We build the matrix by collecting $\mathbf{h}_k=[h_{1k},\ldots,h_{Mk}]^T$ in $\mathbf{H}=[\mathbf{h}_1,\ldots,\mathbf{h}_K]\in\mathbb{C}^{M\times K}$.

\subsection{Joint Precoding and Quantization}
\label{subsec:tp_signal_model}

At symbol index $t$, the vector $\mathbf{s}[t]=[s_1[t],\ldots,s_K[t]]^T$ collects the current symbols of the $K$ streams, where $s_k[t]$ is intended for \gls{ue}~$k$. The symbol vectors are zero-mean and independent over $t$, with independent user streams and $\mathbb{E}\{\mathbf{s}[t]\mathbf{s}^H[t]\}=\mathbf{I}_K$. From $\mathbf{H}$ and $\mathbf{s}[t]$, the precoder $f$ directly selects the transmit vector of all \glspl{ap} from a finite alphabet as $\tilde{\mathbf{y}}[t]=f(\mathbf{H},\mathbf{s}[t])\in\mathcal{X}_b^M$, whose $m$-th entry $\tilde{y}_m[t]$ is the sample forwarded to \gls{ap}~$m$. The alphabet $\mathcal{X}_b=\mathcal{L}_b+j\mathcal{L}_b$ is built from a fixed real level set $\mathcal{L}_b=\{\ell_1,\ldots,\ell_L\}\subset\mathbb{R}$ with $L=2^b$ levels, shared by all I/Q branches, so that each sample can be conveyed over the fronthaul by two $b$-bit level indices. For $b\ge2$, we use Lloyd--Max levels~\cite{max1960,lloyd1982} for a Gaussian input of variance $1/2$. For $b=1$, $\mathcal{L}_1=\{-\ell_1,\ell_1\}$, and the level magnitude is absorbed by the common gain $\eta$ in \eqref{eq:tp_power}. Quantized linear precoding is a special case of $f$, in which the $b$-bit \gls{dac} quantizer $\mathcal{Q}_b(\cdot)$ maps each I/Q component of a linear precoder output to its nearest level in $\mathcal{L}_b$.

The local \gls{rf} chains of all \glspl{ap} scale their samples by the same gain $\eta>0$, which yields the transmit vector
\begin{equation}
\mathbf{y}[t] = \eta\, \tilde{\mathbf{y}}[t]
\label{eq:tp_power}
\end{equation}
where $\eta=\sqrt{P_t/\mathbb{E}\{\|\tilde{\mathbf{y}}[t]\|^2\}}$ sets the total transmit power to $P_t$. The expectation is over symbols for fixed $\mathbf{H}$ and is estimated using $N_s$ symbol vectors in the numerical evaluation. No separate gain is applied per \gls{ap}, and the scaled samples satisfy $\mathbf{y}[t]\in\eta\mathcal{X}_b^M$. In equivalent complex baseband, the signal received by \gls{ue}~$k$ is
\begin{equation}
r_k[t] = \mathbf{h}_k^T \mathbf{y}[t] + n_k[t]
\label{eq:tp_received}
\end{equation}
where $n_k[t]\sim\mathcal{CN}(0,\sigma_n^2)$ is the additive noise with $\sigma_n^2=P_t/\mathrm{SNR}$.

\section{Problem Formulation}
\label{sec:tp_problem}

\subsection{Bussgang Decomposition of the Quantized Transmit Signal}
\label{subsec:tp_bussgang}

For fixed $\mathbf{H}$, a Bussgang-type decomposition~\cite{bussgang1952,jacobsson2017} characterizes the nonlinear transmit signal and the covariance of its residual as
\begin{equation}
\mathbf{y}[t] = \mathbf{G}\, \mathbf{s}[t] + \mathbf{q}[t], \quad \mathbf{C}_q \triangleq \mathbb{E}\{\mathbf{q}[t]\mathbf{q}^H[t]\}\in\mathbb{C}^{M\times M}
\label{eq:tp_bussgang}
\end{equation}
where $\mathbf{G}=\mathbb{E}\{\mathbf{y}[t]\mathbf{s}^H[t]\}\in\mathbb{C}^{M\times K}$ is the linear minimum mean-square-error gain and $\mathbf{q}[t]$ is a residual uncorrelated with the symbols with $\mathbb{E}\{\mathbf{q}[t]\mathbf{s}^H[t]\}=\mathbf{0}$. Since the levels of all \glspl{ap} depend on the same symbol vector, $\mathbf{C}_q$ is generally non-diagonal. Its off-diagonal entries let the distortions of different \glspl{ap} reinforce or partly cancel at a \gls{ue}, which a precoder can exploit by selecting all levels jointly.

\subsection{Achievable Sum-Rate Lower Bound}
\label{subsec:tp_rate}

The rate analysis assumes independent Gaussian symbols, $\mathbf{s}[t]\sim\mathcal{CN}(\mathbf{0},\mathbf{I}_K)$, which are also used to train the models in \cref{sec:tp_results}. Substituting \eqref{eq:tp_bussgang} into \eqref{eq:tp_received} gives
\begin{equation}
r_k[t] = \underbrace{\mathbf{h}_k^T\mathbf{g}_k\,s_k[t]}_{\text{desired signal}}
+ \underbrace{\sum_{j\ne k}\mathbf{h}_k^T\mathbf{g}_j\,s_j[t]}_{\text{multi-user interference}}
+ \underbrace{\mathbf{h}_k^T\mathbf{q}[t]}_{\text{distortion}}
+ \underbrace{n_k[t]}_{\text{noise}}
\label{eq:tp_rx_decomp}
\end{equation}
where $\mathbf{g}_k$ is column $k$ of $\mathbf{G}$. The last three terms are uncorrelated with $s_k[t]$. With the effective desired-signal gain known at the receiver, the worst-case uncorrelated-noise bound~\cite{hassibi2003} gives a rate lower bound based on the signal-to-interference-plus-noise-and-distortion ratio (SINDR)
\begin{equation}
\mathrm{SINDR}_k = \frac{\big|\mathbf{h}_k^T\mathbf{g}_k\big|^2}{\sum_{j\ne k}\big|\mathbf{h}_k^T\mathbf{g}_j\big|^2 + \mathbf{h}_k^T\mathbf{C}_q\mathbf{h}_k^{*} + \sigma_n^2}.
\label{eq:tp_sindr}
\end{equation}
Summing the user bounds gives
\begin{equation}
R_{\mathrm{sum}}(\mathbf{H}) = \sum_{k=1}^{K}\log_2\!\left(1+\mathrm{SINDR}_k\right)
\label{eq:tp_rsum}
\end{equation}
We refer to $R_{\mathrm{sum}}(\mathbf{H})$ as the sum rate and to its average $\mathbb{E}_{\mathbf{H}}\{R_{\mathrm{sum}}(\mathbf{H})\}$, the rate objective, as the ergodic sum rate.

\subsection{Sum-Rate Maximization Problem}
\label{subsec:tp_problem}

For a given channel realization, the precoder is the complete map $\mathbf{s}\mapsto f(\mathbf{H},\mathbf{s})$ from symbol vectors to admissible transmit vectors. Through \eqref{eq:tp_power} and \eqref{eq:tp_bussgang}, this map determines $\eta$, $\mathbf{G}$, and $\mathbf{C}_q$ and hence $R_{\mathrm{sum}}(\mathbf{H})$. We seek the map that solves
\begin{equation}
\begin{aligned}
\max_{f}\quad & \mathbb{E}_{\mathbf{H}}\{R_{\mathrm{sum}}(\mathbf{H})\}\\
\mathrm{s.t.}\quad & f(\mathbf{H},\mathbf{s})\in\mathcal{X}_b^M \quad \forall\,\mathbf{H},\mathbf{s}
\end{aligned}
\label{eq:tp_problem}
\end{equation}
where the transmit power constraint is enforced by the normalization \eqref{eq:tp_power}. Problem \eqref{eq:tp_problem} poses three practical difficulties. First, for every symbol vector, $f$ selects one of $|\mathcal{X}_b|^M=2^{2bM}$ candidate transmit vectors, which makes exhaustive search impractical. Second, the objective depends on the transmit vectors only through the second-order statistics $\eta$, $\mathbf{G}$, and $\mathbf{C}_q$ over all symbol vectors that share $\mathbf{H}$. The levels of one symbol vector therefore cannot be optimized individually, since their effect on the rate depends on the levels of all other symbol vectors. Third, a transmit vector must be produced for every symbol vector at the symbol rate, which makes real-time processing challenging. To address these problems, we parameterize $f$ by a \gls{gnn} that selects each discrete transmit vector in one forward pass of fixed depth, without per-symbol iterations. Each transmit vector depends only on $\mathbf{H}$ and its own symbol vector, so all symbol vectors within one channel coherence time can be processed in parallel in a single batched inference. The \gls{gnn} is trained offline on the objective in \eqref{eq:tp_problem}, which accounts for all symbol vectors of a channel jointly.

\section{Proposed GNN-Based Training Framework}
\label{sec:tp_gnn}
\begin{figure}[t]
    \centering
    \includegraphics[width=\columnwidth]{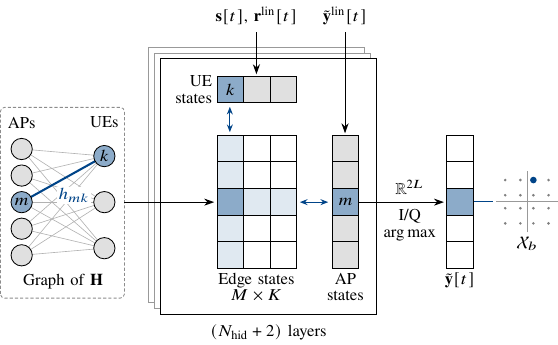}
    \caption{Bipartite \gls{gnn} for joint I/Q-level selection.}
    \label{fig:gnn_architecture}
\end{figure}

\cref{fig:gnn_architecture} illustrates the precoder, which realizes $f$ using a bipartite \gls{gnn}. Its graph representation and message-passing layers follow our earlier linear precoder~\cite{miao2026testbed}, whose network maps \gls{csi} to one continuous complex precoding coefficient per edge. To select discrete levels, the network here additionally takes the current user symbols and outputs per-\gls{ap} logits over the I/Q levels, which are trained with the straight-through Gumbel-softmax approach of~\cite{feys2025}. Shared weights and mean aggregation make the mapping equivariant to \gls{ap} and \gls{ue} permutations.

\subsection{Graph Representation and Input Features}
\label{subsec:tp_graph}

The edge and \gls{ue} node features are initialized in $\mathbb{R}^4$, and the \gls{ap} node features in $\mathbb{R}^2$.

\subsubsection{Edge features}
Cell-free channel magnitudes span several orders of magnitude because of path loss and shadowing. To keep phase features from shrinking with link magnitude, the initial edge feature separates phase from logarithmic magnitude as
\begin{equation}
\mathbf{z}_{mk}^{(0)} = \left[\cos\angle h_{mk},\; \sin\angle h_{mk},\; \bar{a}_{mk},\; \bar{c}\right]^T \in \mathbb{R}^4
\label{eq:tp_edge_init}
\end{equation}
with
\begin{equation}
a_{mk} = \log\frac{|h_{mk}|}{\|\mathbf{H}\|_F}, \quad c = \log\|\mathbf{H}\|_F
\label{eq:tp_edge_logfeat}
\end{equation}
where bars denote standardization to zero mean and unit variance over the training set. The phase pair has unit norm regardless of link strength. The relative magnitude $\bar{a}_{mk}$ compresses the dynamic range, while $\bar{c}$ stores the absolute channel scale.

\subsubsection{Node features}
\label{subsubsec:tp_warmstart}

Each \gls{ap} node carries the level that a quantized linear reference assigns to that \gls{ap}. Each \gls{ue} node carries its intended symbol and the noiseless signal that the \gls{ue} would receive under this reference, computed at the \gls{cpu}. We use
\begin{equation}
\mathbf{W}^{\mathrm{lin}} =
\begin{cases}
\alpha\,\mathbf{H}^{*} & K=1 \quad \text{(MRT)}\\[3pt]
\alpha\,\mathbf{H}^{*}\left(\mathbf{H}^{T}\mathbf{H}^{*}\right)^{-1} & K>1 \quad \text{(ZF)}
\end{cases}
\label{eq:tp_wlin}
\end{equation}
with $\|\mathbf{W}^{\mathrm{lin}}\|_F^2=P_t$ and $\mathbf{x}^{\mathrm{lin}}[t]=\mathbf{W}^{\mathrm{lin}}\mathbf{s}[t]$. Normalizing each component to unit variance before I/Q quantization, as the Lloyd--Max levels assume, gives
\begin{equation}
\tilde{y}^{\mathrm{lin}}_m[t] = \mathcal{Q}_b\!\left(\frac{x^{\mathrm{lin}}_m[t]}{\left\|\mathbf{w}^{\mathrm{lin}}_m\right\|}\right) \in \mathcal{X}_b
\label{eq:tp_warmstart}
\end{equation}
where $\mathbf{w}^{\mathrm{lin}}_m$ is row $m$ of $\mathbf{W}^{\mathrm{lin}}$. The initial node features are
\begin{align}
\mathbf{z}_m^{(0)} &= \left[\frac{\Re\{\tilde{y}^{\mathrm{lin}}_m[t]\}}{\ell_{\max}},\; \frac{\Im\{\tilde{y}^{\mathrm{lin}}_m[t]\}}{\ell_{\max}}\right]^T \label{eq:tp_ap_init}\\
\mathbf{z}_k^{(0)} &= \left[\Re\{s_k[t]\},\; \Im\{s_k[t]\},\; \frac{\Re\{r^{\mathrm{lin}}_k[t]\}}{\varrho},\; \frac{\Im\{r^{\mathrm{lin}}_k[t]\}}{\varrho}\right]^T \label{eq:tp_ue_init}
\end{align}
where $\mathbf{r}^{\mathrm{lin}}[t]=\mathbf{H}^{T}\tilde{\mathbf{y}}^{\mathrm{lin}}[t]$, $\ell_{\max}=\max_i|\ell_i|$, and $\varrho=\|\mathbf{H}\|_F\sqrt{P_t}$. Together, these features describe a feasible level assignment and its collective effect at the users, which the network can refine instead of selecting the levels from scratch. The reference serves only as an input, and the network is not initialized to reproduce it. Instead, all weights use Xavier-uniform initialization~\cite{glorot2010}, which draws each entry from a uniform distribution whose variance is scaled by the input and output dimensions of its layer, so that activation and gradient magnitudes are preserved across layers. The initial edge features depend only on $\mathbf{H}$ and are shared by all symbol vectors of a channel realization, whereas the initial node features are recomputed for every symbol vector.

\subsection{Message-Passing Layers}

The network has an input layer ($4\to d$ for edges and \gls{ue} nodes, $2\to d$ for \gls{ap} nodes), $N_{\mathrm{hid}}$ hidden layers ($d\to d$), and an output layer ($d\to2L$). At layer $l=0,\ldots,N_{\mathrm{hid}}+1$, the edge update is
\begin{equation}
\mathbf{z}_{mk}^{(l+1)} = \sigma\!\left(\mathbf{W}_{\mathrm{e}}^{(l)}\mathbf{z}_{mk}^{(l)} + \mathbf{W}_{\mathrm{a}}^{(l)}\mathbf{z}_m^{(l)} + \mathbf{W}_{\mathrm{u}}^{(l)}\mathbf{z}_k^{(l)}\right)
\label{eq:tp_edge_update}
\end{equation}
where $\sigma$ is LeakyReLU with slope $0.01$ for negative inputs, and the weight matrices are shared across edges. Mean pooling over the incident edges forms the node messages
\begin{equation}
\mathbf{n}_m^{(l+1)} = \frac{1}{K}\sum_{k=1}^{K}\mathbf{z}_{mk}^{(l+1)}, \quad
\mathbf{n}_k^{(l+1)} = \frac{1}{M}\sum_{m=1}^{M}\mathbf{z}_{mk}^{(l+1)}
\label{eq:tp_message}
\end{equation}
which combine with the previous node states through
\begin{align}
\mathbf{z}_m^{(l+1)} &= \sigma\!\left(\mathbf{W}_{\mathrm{a,self}}^{(l)}\mathbf{z}_m^{(l)} + \mathbf{W}_{\mathrm{a,nb}}^{(l)}\mathbf{n}_m^{(l+1)}\right) \label{eq:tp_ap_update}\\
\mathbf{z}_k^{(l+1)} &= \sigma\!\left(\mathbf{W}_{\mathrm{u,self}}^{(l)}\mathbf{z}_k^{(l)} + \mathbf{W}_{\mathrm{u,nb}}^{(l)}\mathbf{n}_k^{(l+1)}\right). \label{eq:tp_ue_update}
\end{align}
Since only the \gls{ap} node states are needed in the output layer, \eqref{eq:tp_ue_update} is skipped there, and \eqref{eq:tp_ap_update} without $\sigma$ yields the logits $\mathbf{z}_m^{(N_{\mathrm{hid}}+2)}\in\mathbb{R}^{2L}$.

\subsection{Output Mapping to Quantized Transmit Levels}
\label{subsec:tp_output}

Each \gls{ap} node output is split into I/Q logits $\boldsymbol{\lambda}_m^{\Re},\boldsymbol{\lambda}_m^{\Im}\in\mathbb{R}^L$. Selecting a level by $\arg\max$ is not differentiable, and a softmax relaxation would restore the gradient only by giving up discrete outputs. Following~\cite{feys2025}, training therefore uses straight-through Gumbel-softmax~\cite{jang2017,bengio2013ste}, which keeps the levels discrete in the forward pass and samples them with Gumbel noise to avoid greedy suboptimal solutions. The forward pass selects a level through
\begin{equation}
\hat{p}_{m,i}^{\Re} = \mathds{1}\!\left[i = \arg\max_{i'}\left(\lambda_{m,i'}^{\Re} + \epsilon_{i'}\right)\right]
\label{eq:tp_gumbel_fwd}
\end{equation}
where $\epsilon_i=-\log(-\log u_i)$ is Gumbel noise with $u_i\sim\mathcal{U}(0,1)$. The selected real level is $\Re\{\tilde{y}_m[t]\}=\sum_{i=1}^{L}\hat{p}_{m,i}^{\Re}\ell_i$, and the imaginary level is obtained analogously, which ensures $\tilde{y}_m[t]\in\mathcal{X}_b$. The backward pass uses the gradient of the softmax relaxation of the perturbed logits with temperature $\tau>0$, $\tilde{p}_{m,i}^{\Re}\propto\exp\!\big((\lambda_{m,i}^{\Re}+\epsilon_i)/\tau\big)$. Deployment sets $\epsilon_i=0$ and uses deterministic $\arg\max$.

\subsection{Sample-Based Bussgang Estimation}
\label{subsec:tp_bussgang_fit}

Training replaces the expectations in \eqref{eq:tp_problem} by sample averages. For each channel $\mathbf{H}$, the network processes $N_s$ independent symbol vectors $\mathbf{s}^{(n)}$ and produces power-normalized transmit vectors $\mathbf{y}^{(n)}$, $n=1,\ldots,N_s$. The sample estimates of the gain and the distortion covariance are
\begin{equation}
\hat{\mathbf{G}} = \frac{1}{N_s}\sum_{n=1}^{N_s}\mathbf{y}^{(n)}\mathbf{s}^{(n)H}, \quad
\hat{\mathbf{C}}_{q} = \frac{1}{N_s}\sum_{n=1}^{N_s}\hat{\mathbf{q}}^{(n)}\hat{\mathbf{q}}^{(n)H}
\label{eq:tp_G_hat}
\end{equation}
where $\hat{\mathbf{q}}^{(n)}=\mathbf{y}^{(n)}-\hat{\mathbf{G}}\mathbf{s}^{(n)}$ is the residual. Substituting these estimates into \eqref{eq:tp_sindr}--\eqref{eq:tp_rsum} yields the differentiable rate $\hat{R}_{\mathrm{sum}}(\mathbf{H})$.

For finite $N_s$, the sample symbol covariance generally differs from $\mathbf{I}_K$. Even for a linear precoder, the sample cross-moment estimate in \eqref{eq:tp_G_hat} can introduce spurious inter-user interference and residual distortion into the estimated SINDR. These terms can cause apparent saturation at high \gls{snr}, including for unquantized references. For all rates reported in \cref{sec:tp_results}, we instead use the least-squares estimate
\begin{equation}
\hat{\mathbf{G}}_{\mathrm{LS}} = \left(\sum_{n=1}^{N_s}\mathbf{y}^{(n)}\mathbf{s}^{(n)H}\right)\left(\sum_{n=1}^{N_s}\mathbf{s}^{(n)}\mathbf{s}^{(n)H}\right)^{-1}
\label{eq:tp_G_ls}
\end{equation}
to compute the gain $\mathbf{g}_k$ in \eqref{eq:tp_sindr} and the residuals used to estimate $\hat{\mathbf{C}}_q$ in \eqref{eq:tp_G_hat}. When the sample symbol covariance is nonsingular and all transmit vectors are generated by the same linear mapping of the symbol vectors, the least-squares estimate recovers that mapping exactly and yields zero residuals, eliminating this source of artificial saturation.

\subsection{Loss Function and Logit Regularization}
\label{subsec:tp_loss}

Over a mini-batch $\mathcal{B}$ of independent channels, the loss is the average negative sum rate
\begin{equation}
\mathcal{J} = -\frac{1}{|\mathcal{B}|}\sum_{i\in\mathcal{B}} \hat{R}_{\mathrm{sum}}\big(\mathbf{H}^{(i)}\big).
\label{eq:tp_loss}
\end{equation}
When logit gaps greatly exceed the softmax temperature $\tau$, the softmax relaxation becomes numerically one-hot and its gradients vanish. With the quantized linear reference as input, training can then stall at the reference rate. To mitigate softmax saturation during training, we penalize large logit magnitudes using
$\mathcal{J}_{\mathrm{reg}} = \mathcal{J} + \mu\,\overline{\lambda^{2}}$,
where $\overline{\lambda^{2}}$ is the mean of the squared I/Q logits over all \glspl{ap}, symbol realizations, and channel realizations in the mini-batch. At deployment, the hard $\arg\max$ selects the quantization level based only on the ordering of the logits for each I or Q decision. The penalty limits the logit gaps and thus preserves the gradients of the relaxation. We minimize $\mathcal{J}_{\mathrm{reg}}$ with Adam~\cite{kingma2015}, and \cref{tab:tp_sim_params} specifies the choice of $\mu$.

\section{Baseline Methods}
\label{sec:tp_baselines}

\begin{table}[t]
  \centering
  \begin{threeparttable}
  \caption{Simulation and training parameters.}
  \label{tab:tp_sim_params}
  \footnotesize
  \begin{tabular*}{\columnwidth}{@{\extracolsep{\fill}}ll@{}}
    \toprule
    Parameter & Value \\
    \midrule
    \multicolumn{2}{@{}l}{\emph{System and channel}} \\
    \glspl{ap}, area & $M=40$, $100\times100$~m$^2$ \\
    \glspl{ue} & $K\in\{1,2,4,6\}$ \\
    Path loss & $-30-37\log_{10}d_{mk}$~dB, $d_{mk}\ge10$~m \\
    Shadowing & log-normal, standard deviation $8$~dB \\
    \gls{dac} resolution & $b\in\{1,2,3\}$ bits per I/Q branch \\
    Data symbols & $\mathcal{CN}(0,1)$, Gray 16-QAM for \acrshort{ber} \\
    Block length & $N_s=125$ symbol vectors \\
    \midrule
    \multicolumn{2}{@{}l}{\emph{\gls{gnn} and training}} \\
    Hidden layers, width & $N_{\mathrm{hid}}=4$, $d=128$\\
    Training channels & $100{,}000$ at $\mathrm{SNR}=20$~dB \\
    Mini-batch size & $128$ channel realizations \\
    GNN training epochs & $15$ \\
    Learning rate & cosine~\cite{loshchilov2017}, $10^{-3}$ to $5\times10^{-5}$ \\
    Temperature & linear, $1$ to $0.25$ over $3$ epochs, then fixed \\
    Logit penalty &$\mu=0.1$ for $K\ge2$, $\mu=0$ for $K=1$ \\
    Validation / test channels & $2048$ / $2048$ \\
    \midrule
    \multicolumn{2}{@{}l}{\emph{Baselines}} \\
    \gls{wmmse} & $150$ iterations per initialization \\
    IDE & $100$ iterations, damping factor $0.95$ \\
    SQUID & $50$ iterations, relaxation parameter $1$ \\
    GNN-GD & $200$ Adam steps, temperature $1$ to $0.1$ \\
    \bottomrule
  \end{tabular*}
  \end{threeparttable}
\end{table}

The proposed precoder is compared with quantized linear precoders, symbol-level precoders designed for finite transmit alphabets, and a per-channel refinement of its own output. All methods use the level set $\mathcal{L}_b$ of \cref{subsec:tp_signal_model} and the power normalization \eqref{eq:tp_power}, and their rates are evaluated with the same Bussgang-based expressions as for the \gls{gnn}.

\subsection{Quantized Linear Precoders}
\label{subsec:tp_base_linear}

\emph{RZF/MRT}: \gls{rzf} $\mathbf{W}^{\mathrm{rzf}}=\alpha\mathbf{H}^{*}(\mathbf{H}^{T}\mathbf{H}^{*}+K\sigma_n^2/P_t\,\mathbf{I}_K)^{-1}$ for $K>1$, recomputed for every \gls{snr}, and \gls{mrt} for $K=1$, each replacing $\mathbf{W}^{\mathrm{lin}}$ in \eqref{eq:tp_warmstart}.\footnote{In a variant of the linear baselines, each \gls{ap} divides its
signal $x_m$ by $\|\mathbf{w}_m\|$ before quantization and applies an
analog gain of $\|\mathbf{w}_m\|$ to its \gls{dac} output, giving
$y_m\propto\|\mathbf{w}_m\|\,\mathcal{Q}_b(x_m/\|\mathbf{w}_m\|)$.
The \gls{gnn} uses a single power-normalization factor $\eta$ shared by
all \glspl{ap}.} Since \gls{rzf} approaches the \gls{zf} input reference of the \gls{gnn} at high \gls{snr}, the comparison largely isolates the gain of the learned mapping. Without the \gls{dac} quantization, \gls{rzf}/\gls{mrt} serves as an unquantized reference.

\emph{WMMSE}: the sum-rate \gls{wmmse} precoder~\cite{shi2011}, which maximizes the unquantized linear sum rate and is computed for every channel realization and \gls{snr}. Since \gls{wmmse} converges only to a stationary point which is not necessarily the global optimum, we run it from \gls{rzf}, \gls{mrt}, and \gls{zf} initializations and keep the solution with the highest unquantized sum rate. The selected precoder replaces $\mathbf{W}^{\mathrm{lin}}$ in \eqref{eq:tp_warmstart}, and its unquantized version serves as another $b=\infty$ reference. For $K=1$, \gls{wmmse} coincides with \gls{mrt}. In \cref{sec:tp_results,sec:tp_complexity,sec:tp_ota}, \gls{rzf}/\gls{mrt} and \gls{wmmse} denote these quantized precoders, and their $b=\infty$ references are labeled unquantized.

\subsection{Symbol-Level Precoders for Finite Alphabets}
\label{subsec:tp_base_symbol}

Symbol-level precoders search the finite transmit alphabet directly instead of quantizing the output of a linear precoder. For each symbol vector, they approximately minimize $\|\mathbf{s}[t]-\beta\mathbf{H}^T\mathbf{x}[t]\|^2$ over $\mathbf{x}[t]\in\bar{\mathcal{X}}_b^M$ for a fixed precoding factor $\beta$, where $\bar{\mathcal{X}}_b=\mathcal{X}_b/\sqrt{M}$ is the normalized alphabet, with $\ell_1=1/\sqrt{2}$ for $b=1$. Intuitively, they select the transmit vector whose scaled noiseless received signal best matches the intended symbols. Like the \gls{gnn}, they choose the levels of all \glspl{ap} jointly and can therefore shape the quantization distortion, but they do so by an iterative optimization for every symbol vector.

\emph{IDE}: iterative discrete estimation~\cite{wang2018ide} combines an unbiased linear estimation step with projection onto the finite transmit alphabet. Since it supports arbitrary finite alphabets, it is evaluated for all $b$. We use IDE rather than IDE2 as the performance benchmark, following the error-rate comparison in~\cite{wang2018ide}. For IDE with calibrated $\beta$, we adapt $\beta$ with~\cite[eq.~(26)]{wang2018ide} on an independent block for each channel realization and \gls{snr}, then hold it fixed while precoding each symbol vector separately, as the \gls{gnn} does. For IDE with block $\beta$, we adapt it on the block to be transmitted, which requires buffering, as for GNN-GD.

\emph{SQUID}: squared-infinity-norm Douglas--Rachford splitting~\cite{jacobsson2017} solves a convex relaxation of the 1-bit precoding problem and then maps the solution to the alphabet by its sign. Since it is restricted to 1-bit alphabets, it serves as an additional baseline for $b=1$.

\subsection{Gradient-Based Refinement}
\label{subsec:tp_base_gd}

\emph{GNN-GD}: a per-channel iterative refinement of the \gls{gnn} output. Under a softmax relaxation, we use Adam to jointly optimize all $2MN_s$ logit vectors for sum-rate maximization. During refinement, we gradually decrease the softmax temperature $\tau$ to bring each soft level selection closer to a hard quantization decision. The hard-quantized iterate with the highest sum rate is retained, ensuring that GNN-GD achieves a sum rate at least as high as that of the \gls{gnn}. This locally refined solution serves as a numerical performance reference at the cost of block buffering and iterative processing.

\section{Computational Complexity and Inference Time}
\label{sec:tp_complexity}

Following~\cite{feys2025}, we count real multiplications and additions (FLOPs), excluding activations and comparisons. The node-dependent terms in \eqref{eq:tp_edge_update} are computed once per node and broadcast to the incident edges, which reduces the edge update from $3MK$ to $MK+M+K$ matrix--vector products. Including the output layer, which updates only the \gls{ap} nodes, the cost per symbol vector is
\begin{equation}
C_{\mathrm{GNN}} = \mathcal{O}\!\left(N_{\mathrm{hid}}(MK+M+K)\,d^2 + 2^{b}MKd + 2^{2b}M\right)
\label{eq:tp_flops_gnn}
\end{equation}
FLOPs, dominated by the hidden layers. Computing the input features adds $\mathcal{O}(MK^2+K^3)$ operations per channel realization and $\mathcal{O}(MK)$ per symbol vector, which is negligible.

\cref{tab:tp_complexity} reports the computational cost and CPU processing times of the proposed \gls{gnn} and the baseline precoders. Inference times are medians over $50$ runs ($10$ channels, $5$ runs each) on an Intel Core Ultra 7 155U processor with PyTorch~2.8, using float32 for the \gls{gnn} and float64 for the baselines, and include all channel and symbol processing.

The dense matrix operations within each \gls{gnn} layer can run concurrently across the graph, allowing the proposed precoder to benefit more from multithreading than IDE and SQUID, whose successive iterations depend on the preceding results. Moreover, the \gls{gnn} decides each symbol vector separately and uses block statistics only for its common gain $\eta$, whereas GNN-GD and IDE with block $\beta$ couple all symbol decisions of a block. Calibrated IDE runs IDE twice, to calibrate $\beta$ and to precode, but the calibration can be shared by all blocks of the same channel.

For $K=6$ and $b=2$, increasing the number of CPU threads from $1$ to $16$ reduces the median \gls{gnn} processing time from $147$ to $70$~ms per block, a $2.1\times$ speedup. With $16$ threads, the \gls{gnn} also processes each block faster than either IDE variant in~\cref{tab:tp_complexity}.

\begin{table}[t]
  \centering
  \caption{Computational cost and CPU inference time per block with $1$\,/\,$16$ threads for $M=40$, $K=6$, $N_s=125$, and $b=2$ ($b=1$ for SQUID), where $I$ denotes iterations.}
  \label{tab:tp_complexity}
  \footnotesize
  \setlength{\tabcolsep}{3pt}
  \begin{tabular*}{\columnwidth}{@{\extracolsep{\fill}}llcc@{}}
    \toprule
    Method & Complexity & FLOPs & \begin{tabular}[b]{@{}c@{}}Inference\\time [ms]\end{tabular} \\
    \midrule
    \multicolumn{4}{@{}l}{\emph{Quantized linear precoding}} \\
    \gls{rzf} & $\mathcal{O}(MK^2+K^3+N_sMK)$ & $2.7\times10^{5}$ & $0.80$\,/\,$1.16$ \\
    \gls{wmmse} & $\mathcal{O}\big(I(MK^2+K^3)+N_sMK\big)$ & $1.5\times10^{7}$ & $1193$\,/\,$1182$ \\
    \addlinespace
    \multicolumn{4}{@{}l}{\emph{Symbol-level precoding}} \\
    IDE, calibrated $\beta$ & $\mathcal{O}\big(IN_s(MK^2+K^3)\big)$ & $6.2\times10^{8}$ & $279$\,/\,$429$ \\
    IDE, block $\beta$ & $\mathcal{O}\big(IN_s(MK^2+K^3)\big)$ & $3.1\times10^{8}$ & $140$\,/\,$218$ \\
    SQUID & $\mathcal{O}\big(IN_sM(K+\log M)\big)$ & $3.2\times10^{7}$ & $41$\,/\,$54$ \\
    \gls{gnn} (proposed) & $\mathcal{O}\big(N_sN_{\mathrm{hid}}(MK+M+K)d^2\big)$ & $6.6\times10^{9}$ & $147$\,/\,$70$ \\
    GNN-GD & \begin{tabular}[c]{@{}l@{}}$N_sC_{\mathrm{GNN}}+$\\$\mathcal{O}\big(IN_sM(K+2^b)\big)$\end{tabular} & $7.4\times10^{9}$ & $1189$\,/\,$1157$ \\
    \bottomrule
  \end{tabular*}
\end{table}

\addtocounter{figure}{1}
\begin{figure*}[!b]
  \centering
  \includegraphics[width=\linewidth]{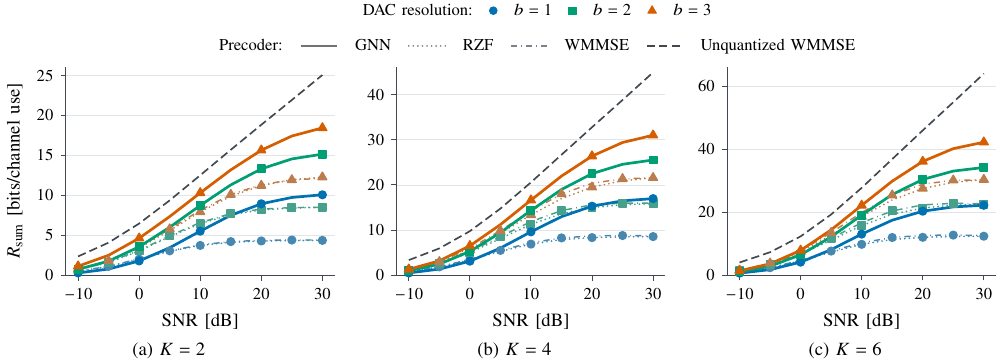}
  \caption{Mean sum rate versus \gls{snr} for $M=40$: (a) $K=2$, (b) $K=4$, and (c) $K=6$.}
  \label{fig:tp_rsum_snr}
\end{figure*}
\addtocounter{figure}{-2}

\begin{figure}[!t]
  \centering
  \includegraphics[width=\columnwidth]{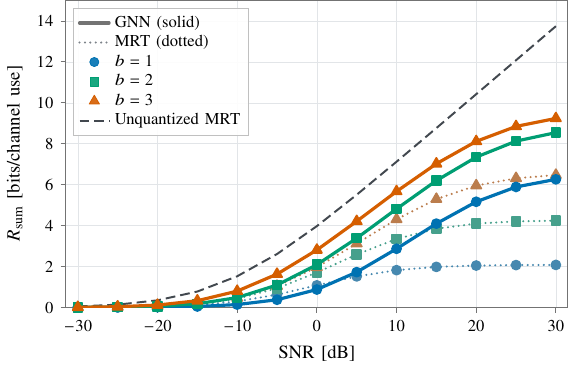}
  \caption{Mean sum rate versus \gls{snr} for $M=40$, $K=1$, and $b=1,2,3$.}
  \label{fig:tp_rsum_M40K1}
\end{figure}
\addtocounter{figure}{1}

\section{Numerical Results}
\label{sec:tp_results}

\subsection{Simulation Setup}
\label{subsec:tp_setup}

\cref{tab:tp_sim_params} lists the system, training, and baseline parameters. The \glspl{ap} are dropped uniformly at random once and kept fixed, whereas the \glspl{ue} are redrawn uniformly at random in every channel realization. The large-scale fading $\zeta_{mk}$ combines log-distance path loss
with log-normal shadowing, using the parameters specified in
\cref{tab:tp_sim_params}. All channels are scaled by a common constant such that the average channel gain $\mathbb{E}\{|h_{mk}|^2\}$ over the data set equals one, which preserves all relative gain differences and refers the transmit \gls{snr} $P_t/\sigma_n^2$ to the average \gls{ap}--\gls{ue} channel gain.

\addtocounter{figure}{1}
\begin{figure*}[!b]
  \centering
  \includegraphics[width=\linewidth]{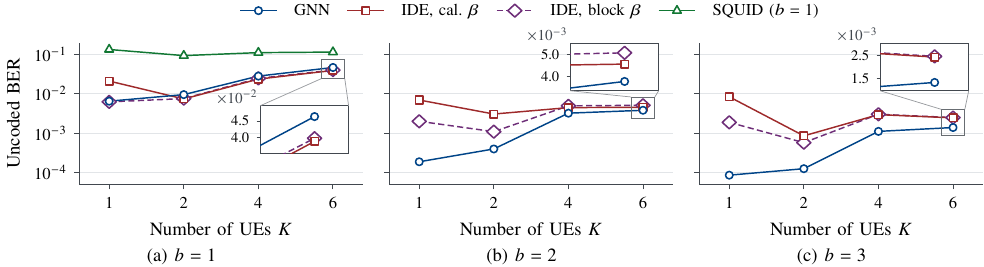}
  \caption{Uncoded \gls{ber} versus the number of \glspl{ue} for 16-QAM ($M=40$, $\mathrm{SNR}=20$~dB). (a) $b=1$. (b) $b=2$. (c) $b=3$.}
  \label{fig:tp_ber_16qam}
\end{figure*}
\addtocounter{figure}{-2}

\begin{figure}[!t]
  \centering
  \includegraphics[width=\linewidth]{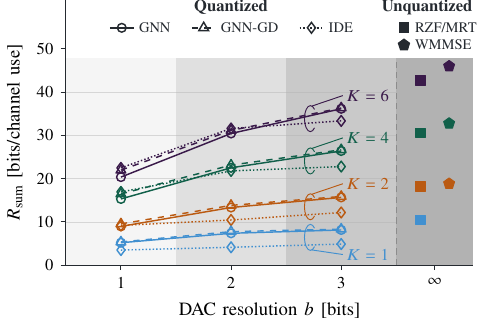}
  \caption{Mean sum rate versus \gls{dac} resolution for $M=40$ at $\mathrm{SNR}=20$~dB. IDE uses calibrated $\beta$.}
  \label{fig:tp_rsum_bits}
\end{figure}
\addtocounter{figure}{1}

\subsection{Single-User Case}
\label{subsec:tp_res_single}

\cref{fig:tp_rsum_M40K1} shows that \gls{mrt} becomes distortion-limited at high \gls{snr}, whereas the \gls{gnn} keeps improving up to $30$~dB, although it is trained only at $20$~dB. At $30$~dB, the 1-bit \gls{gnn} achieves about three times the rate of \gls{mrt}, $6.3$ versus $2.1$~bits/channel use, as observed for a co-located array in~\cite{feys2025icmlcn}.

At low \gls{snr}, the outcome depends on the available amplitude levels. For $b\ge2$, the \gls{gnn} outperforms \gls{mrt} over the entire \gls{snr} range. With $b=1$, all quantization levels have the same magnitude, so the \gls{gnn} shapes quantization distortion through joint phase selection. A single model trained at $20$~dB outperforms 1-bit \gls{mrt} at every tested \gls{snr} from $5$ to $30$~dB. Its rate advantage widens over this range as receiver noise becomes less dominant and reducing quantization distortion has a greater effect on the rate.

The \gls{gnn} can also achieve higher rates than \gls{mrt} with one fewer bit per I/Q branch. At $20$~dB, the 1-bit \gls{gnn} outperforms 2-bit \gls{mrt} ($5.2$ versus $4.1$~bits/channel use), and the 2-bit \gls{gnn} outperforms 3-bit \gls{mrt} ($7.3$ versus $6.0$~bits/channel use).

\subsection{Multi-User Case}
\label{subsec:tp_res_comparison}

\cref{fig:tp_rsum_snr} extends the comparison to $K\in\{2,4,6\}$, with a separate \gls{gnn} trained for each $(K,b)$ pair. At high \gls{snr}, optimizing the linear precoder for ideal \glspl{dac} brings little benefit after quantization, and \gls{wmmse} performs close to \gls{rzf}. By selecting the levels jointly, the \gls{gnn} achieves a much larger gain, reaching $1.8$--$2.3$ times the sum rate of the best quantized linear baseline at $30$~dB for $b=1$ and $1.4$--$1.5$ times for $b=3$.

At low \gls{snr}, the quantized linear baselines outperform the
1-bit \gls{gnn} for all tested values of $K$. \Gls{rzf} and \gls{wmmse} also achieve higher rates than the \gls{gnn} at low \gls{snr} for $b=2$ with $K\ge4$ and for $b=3$ with $K=6$. From $5$~dB upward, the \gls{gnn} outperforms both quantized linear baselines in every tested configuration.

\cref{fig:tp_rsum_snr} also allows a comparison across resolutions at $20$~dB. The \gls{gnn} with $b$ bits exceeds \gls{wmmse} with $b+1$ bits in four of the six cross-resolution comparisons. For $K=6$, for example, the 2-bit \gls{gnn} reaches $30.4$~bits/channel use, compared with $28.9$~bits/channel use for 3-bit \gls{wmmse}. As for $K=1$, one bit per I/Q branch can therefore be saved in most configurations. The two exceptions occur for $b=1$ with $K\ge4$, where the 1-bit \gls{gnn} remains below 2-bit \gls{wmmse}. The absolute gain over \gls{wmmse} peaks at $b=2$ for each $K$, although the relative gain in \cref{tab:tp_gain} decreases with resolution. At this intermediate resolution, the \gls{gnn} already controls the transmit amplitudes, whereas quantization still limits the linear baselines.

When the fronthaul carries packed \gls{dac} level indices, each complex transmit sample requires two indices, one for I and one for Q. Where a $b$-bit \gls{gnn} outperforms a $(b+1)$-bit baseline, using the lower resolution reduces the payload per \gls{ap} from $2(b+1)$ to $2b$ bits per complex sample, a saving of $50\%$ for $b=1$ and $33\%$ for $b=2$ before transport overhead.

A one-bit reduction also lowers the static power of current-steering \glspl{dac} under the $2^b-1$ scaling model~\cite{feys2025}. The overall power trade-off depends on both the processing power at the \gls{cpu} and the radio power at the \glspl{ap}.

\cref{tab:tp_gain} quantifies the gain at $20$~dB over \gls{wmmse} which is the strongest quantized linear baseline. The \gls{gnn} raises the mean sum rate by $25\%$--$152\%$. The gain is largest with 1-bit \glspl{dac} and decreases with $b$ and, for $K\ge2$, with $K$.

\begin{table}[t]
  \centering
  \begin{threeparttable}
  \caption{Relative mean sum-rate gain $\Delta_{\mu}$ of the \gls{gnn} over \gls{wmmse} at $\mathrm{SNR}=20$~dB ($M=40$, $2048$ test channel realizations).}
  \label{tab:tp_gain}
  \footnotesize
  \setlength{\tabcolsep}{4pt}
  \begin{tabular*}{\columnwidth}{@{\extracolsep{\fill}}cccc@{}}
    \toprule
    & \multicolumn{3}{c}{$\Delta_{\mu}$ [\%]} \\
    \cmidrule(l){2-4}
    $K$ & $b=1$ & $b=2$ & $b=3$ \\
    \midrule
    $1$ & $152$ & $79$ & $36$ \\
    $2$ & $105$ & $61$ & $38$ \\
    $4$ & $75$ & $44$ & $29$ \\
    $6$ & $60$ & $36$ & $25$ \\
    \bottomrule
  \end{tabular*}
  \begin{tablenotes}[flushleft]
    \footnotesize
    \item $\Delta_{\mu}=100(T_{\mathrm{GNN}}/T_{\mathrm{WMMSE}}-1)$, where $T$ is the mean sum rate over the channel realizations.
  \end{tablenotes}
  \end{threeparttable}
\end{table}

\subsection{Comparison with Iterative Precoders}
\label{subsec:tp_res_bits}

\cref{fig:tp_rsum_bits} compares the \gls{gnn} at $20$~dB with calibrated IDE (\cref{subsec:tp_base_symbol}), GNN-GD (\cref{subsec:tp_base_gd}), and the unquantized references. At $b=3$, the \gls{gnn} approaches these references. For $K=6$, it reaches $36.1$~bits/channel use, about $79\%$ of the $46.0$~bits/channel use of unquantized \gls{wmmse}.
IDE with calibrated $\beta$ is the strongest baseline at low resolution. For $b=1$ and $K=6$, it reaches $22.5$~bits/channel use, compared with $20.3$~bits/channel use for the \gls{gnn}. IDE also leads for $b=1$ with $K\in\{2,4\}$ and for $b=2$ with $K=6$. The \gls{gnn} leads in the remaining eight configurations, so the one-bit saving observed against the linear baselines holds against IDE only for $K=1$ and for $K=2$ with $b=2$.

GNN-GD indicates how much per-channel refinement can add to the \gls{gnn} output. The gap is largest for $b=1$ and $K=6$, where GNN-GD reaches $21.9$~bits/channel use and a single \gls{gnn} forward pass $20.3$~bits/channel use, or about $93\%$ of the refined rate. The gap grows with $K$ for $b=1$ and $b=2$, whereas the two curves nearly coincide for $b=3$. GNN-GD obtains this additional gain by optimizing separately for every channel realization and \gls{snr}, at the cost quantified in \cref{sec:tp_complexity}.

\subsection{Uncoded BER with 16-QAM Signaling}
\label{subsec:tp_res_ber}

\cref{fig:tp_ber_16qam} evaluates the uncoded \gls{ber} at $20$~dB with 16-QAM symbols, shared by all methods, on the test channels of \cref{subsec:tp_setup}. Each \gls{ue} uses one equalization gain per block, computed from the transmitted symbols and noiseless received samples as $\hat{a}_k=\sum_t\mathbf{h}_k^T\mathbf{y}[t]s_k^*[t]\big/\sum_t|s_k[t]|^2$. Bit-error probabilities are integrated analytically over Gaussian noise with equalized variance $\sigma_n^2/|\hat{a}_k|^2$, which resolves the conditional noise contribution below the inverse number of simulated bits.

The \gls{gnn} achieves a lower \gls{ber} than SQUID in all 1-bit configurations, by factors of $2.5$--$21$, and a lower \gls{ber} than both IDE variants in all eight configurations with $b\ge2$. Both IDE variants achieve a lower \gls{ber} than the \gls{gnn} for $b=1$ with $K\ge2$, three of the four configurations in which calibrated IDE achieves a higher sum rate in~\cref{fig:tp_rsum_bits}. In the fourth, $b=2$ with $K=6$, the \gls{gnn} attains a \gls{ber} of $3.8\times10^{-3}$ versus $4.5\times10^{-3}$ for calibrated IDE, and its sum rate is $3.7\%$ lower. Adapting $\beta$ to the transmitted block lowers the \gls{ber} of IDE by factors of $3.4$--$4.5$ for $K=1$ and of up to $2.8$ for $K=2$, but not for $K\ge4$. For $K=b=1$, it makes IDE comparable to the \gls{gnn}, but only with block buffering. With 1-bit \glspl{dac}, each \gls{ap} transmits a constant-magnitude signal, so the 16-QAM amplitudes are formed through spatial cancellation~\cite{sohrabi2018qam}. For $K=1$, 1-bit \gls{mrt} maps $(1+j)/\sqrt{10}$ and $(3+3j)/\sqrt{10}$ to the same transmit vector because the symbols share the same phase. The \gls{gnn} learns to produce the required amplitudes by jointly selecting the transmit phases.

\section{Over-the-Air Validation}
\label{sec:tp_ota}

\begin{figure*}[!t]
  \centering
  \begin{subfigure}[b]{0.42\linewidth}
    \centering
    \includegraphics[width=\linewidth, trim={240bp 0 11bp 0}, clip]{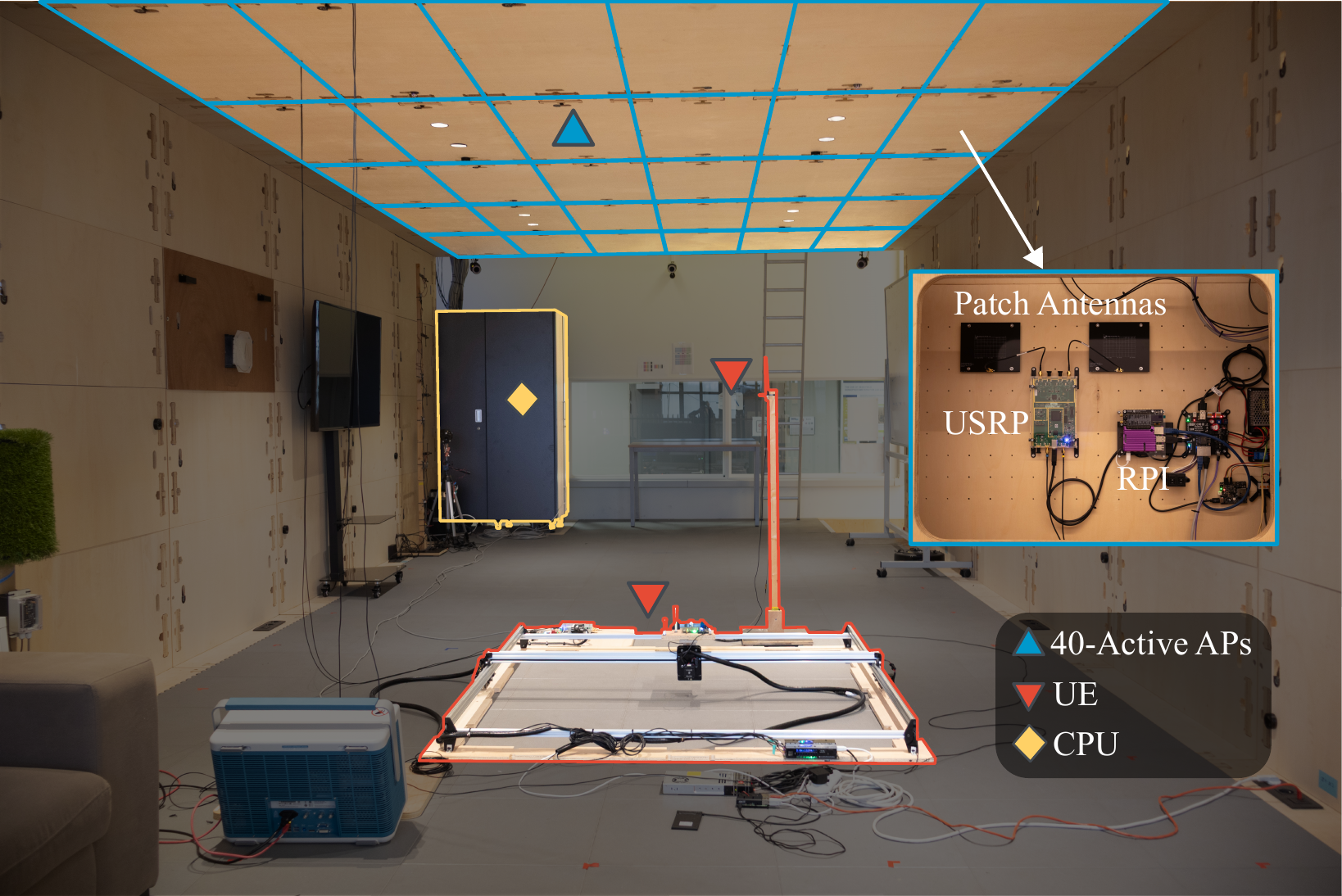}
    \caption{Testbed setup}
    \label{fig:techtile}
  \end{subfigure}\hfill
  \begin{minipage}[b]{0.54\linewidth}
    \begin{subfigure}{\linewidth}
      \centering
      \includegraphics[width=\linewidth]{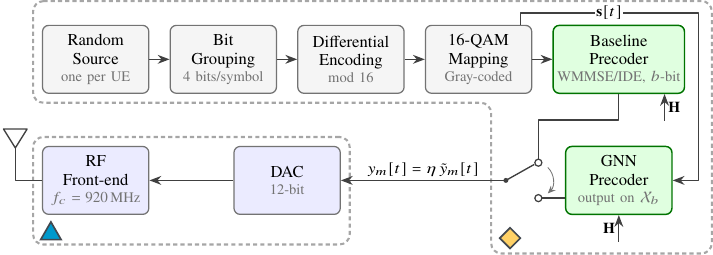}
      \caption{Transmitter (at the CPU and each AP)}
      \label{fig:QAM_tx_chain}
    \end{subfigure}\\[4pt]
    \begin{subfigure}{\linewidth}
      \centering
      \includegraphics[width=\linewidth]{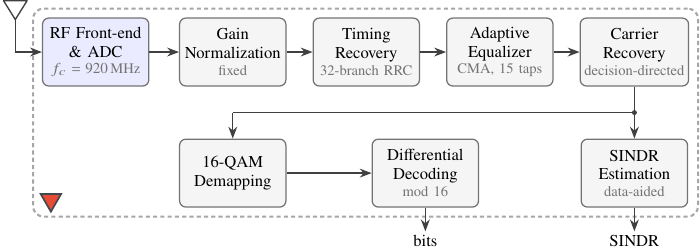}
      \caption{Receiver processing (per UE)}
      \label{fig:QAM_rx_chain}
    \end{subfigure}
  \end{minipage}
  \caption{\gls{ota} experimental setup, in which the $M=40$ \glspl{ap} of the active ceiling array of the Techtile testbed serve $K=2$ \glspl{ue}.}
  \label{fig:ota_setup}
\end{figure*}

Building on the calibration and deployment framework of our earlier single-user power-focusing experiments~\cite{miao2026testbed}, we deploy the finite-alphabet precoders on the Techtile testbed~\cite{ref5}, shown in \cref{fig:ota_setup}. We measure the sum rate to assess the precoders under real hardware impairments and to compare the measured rates with the rate model of \cref{sec:tp_problem}.

\subsection{Testbed and Hardware}
\label{subsec:tp_ota_testbed}

We conduct our \gls{ota} experiments on Techtile, which is a reconfigurable indoor testbed comprising 140 \glspl{usrp}, each equipped with two \gls{rf} chains. The \glspl{ap} jointly serve one or two \glspl{ue} at a carrier frequency of $920$\,MHz, using independent 16-QAM user streams and an emulated \gls{dac} resolution of $b\in\{1,2,3\}$ bits per I/Q branch. Every \gls{ap} and \gls{ue} is a USRP B210 controlled by a \gls{rpi}~5 using \gls{uhd} clients for I/Q streaming. Each \gls{ap} uses a single \gls{rf} chain to transmit its precoded samples. Every \gls{ap} thus has one \gls{dac} pair and one transmit signal $y_m[t]$, consistent with \cref{sec:tp_system_model}. As in~\cite{miao2026testbed}, a common 10\,MHz frequency reference and a \gls{pps} time signal synchronize all \glspl{usrp}. We follow the \gls{tdd} reciprocity calibration procedure in~\cite{miao2026testbed}, using a common $920$\,MHz phase reference distributed over coaxial cables. At each \gls{ap}, we align the uplink \gls{csi} by adding the premeasured cable phase shift to the uplink pilot phase. Before downlink transmission, we subtract both the cable phase shift and the transmit--receive phase offset measured by local loopback from the intended transmit phase.

\subsection{CSI Acquisition and Central Precoding}
The \glspl{ue} transmit uplink pilots in \gls{tdd} mode, from which all coefficients $h_{mk}$ are estimated and, by channel reciprocity, used for downlink precoding. The symbol vector $\mathbf{s}[t]$ collects the independent 16-QAM symbols of the $K$ \glspl{ue} generated by the chain in \cref{fig:QAM_tx_chain}. After collecting the estimated \gls{csi} for all \gls{ap}--\gls{ue} links, the \gls{cpu} uses the resulting channel matrix and the 16-QAM symbols to generate the transmit sequences, applies the common-gain normalization in~\eqref{eq:tp_power}, and distributes each normalized stream $y_m[t]$ to the corresponding \gls{ap}. The baselines are \gls{wmmse} (\cref{subsec:tp_base_linear}) and IDE with calibrated $\beta$ (\cref{subsec:tp_base_symbol}), and unquantized \gls{wmmse} serves as a high-resolution reference.
For \gls{ota} transmission, the \gls{gnn} models are trained for $15$ epochs with 16-QAM symbols on simulated channels generated using the actual \gls{ap} positions, with the loss of \cref{subsec:tp_loss} serving as a surrogate objective for these symbols. For \gls{ota} deployment, we apply the trained models to the measured \gls{csi}, using the same preprocessing and common-gain normalization as in training.
The B210 uses 12-bit \glspl{dac}, so finite-alphabet transmission is emulated at the software baseband interface and the discrete baseband choices are evaluated through the SDR transmit and receive chains.

\subsection{Transmit and Receive Chains}
The transmitter differentially encodes the symbol indices before 16-QAM mapping so that the receiver can recover the data from differences between successive indices in the presence of a fixed quadrant ambiguity after decision-directed carrier recovery. The symbols are transmitted at $50$\,kBd, and each precoded sample is repeated four times at the software interface. No pulse-shaping filter is applied at the transmitter because its interpolated samples would leave $\mathcal{X}_b$, whereas the repetition preserves the finite alphabet at that interface. The rectangular transmit pulse has a null-to-null bandwidth of $100$\,kHz. We model the link as frequency-flat over this bandwidth, consistent with~\eqref{eq:tp_received}. Receiver equalization addresses residual temporal distortion in the measured chain.

The receive chain of \cref{fig:QAM_rx_chain} recovers the symbol timing at two samples per symbol with a maximum-likelihood detector on a polyphase RRC filter~\cite{harris2001} and equalizes with a fractionally spaced constant-modulus equalizer~\cite{godard1980}. The equalizer also removes the \gls{isi} caused by the mismatch between the RRC filter and the rectangular pulse.

\subsection{Measurement Results}
\label{subsec:tp_ota_results}

\begin{figure*}[!t]
  \centering
  \includegraphics[width=\textwidth]{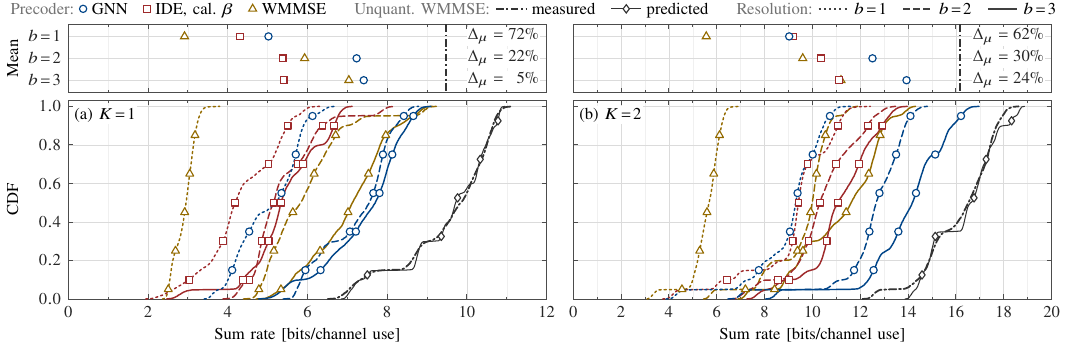}
  \caption{\Glspl{cdf} of the sum rate per block of $N_s=125$ symbol vectors for $M=40$: (a)~$K=1$ and (b)~$K=2$.}
  \label{fig:tp_rate_cdf}
\end{figure*}
The carrier-recovered samples of each \gls{ue} are stored and evaluated offline per block of $N_s=125$ symbol vectors. Since the transmitted symbols are known, the least-squares fit \eqref{eq:tp_G_ls}, with $\mathbf{y}^{(n)}$ replaced by the received sample $r_k^{(n)}$, estimates the effective gains $\mathbf{h}_k^T\mathbf{g}_j$ of all $K$ streams at \gls{ue}~$k$, and the residual power of this fit estimates the distortion-plus-noise power $\mathbf{h}_k^T\mathbf{C}_q\mathbf{h}_k^{*}+\sigma_n^2$. Substituting these estimates into \eqref{eq:tp_sindr} and \eqref{eq:tp_rsum} yields one measured sum rate per block, the same metric as in \cref{sec:tp_results}. The receive-chain gain scales all terms equally and cancels in the SINDR, whereas hardware impairments uncorrelated with the symbols add to the residual power. The 16-QAM symbols serve only as probing signals, and the reported rate is derived from the SINDR rather than the mutual information associated with 16-QAM signaling, which is bounded by $4$~bits/channel use per stream. For each $K$, we evaluate $20$ captures with independent channel realizations and $320$ blocks each.

To compare the measurements with the rate model of \cref{sec:tp_problem}, we predict the sum rate of unquantized \gls{wmmse} from the measured \gls{csi} and the transmitted blocks with \eqref{eq:tp_G_ls} and \eqref{eq:tp_rsum}. As shown in \cref{fig:tp_rate_cdf}, the prediction closely follows the measured \gls{cdf} for both $K=1$ and $K=2$. The small remaining deviation stems from impairments that \eqref{eq:tp_sindr} does not capture exactly, such as \gls{ap} amplitude errors, \gls{pa} nonlinearity, \gls{csi} estimation errors, and residual phase misalignment between the \glspl{ap}, to which the coherent superposition is most sensitive but which the calibration of \cref{subsec:tp_ota_testbed} keeps small.

The measured mean sum rates are consistent with the ranking of the precoders in \cref{fig:tp_rsum_M40K1,fig:tp_rsum_bits}. The \gls{gnn} raises the mean sum rate over \gls{wmmse} by $\Delta_{\mu}=5\%$--$72\%$ (defined in \cref{tab:tp_gain}), with the gain decreasing in $b$, and exceeds calibrated IDE in all configurations except $K=2$ with $b=1$, where the two perform similarly, in line with the lead of IDE at $b=1$ in simulation. For both $K$, the 2-bit \gls{gnn} exceeds both 3-bit baselines, so the one-bit saving of \cref{subsec:tp_res_single,subsec:tp_res_bits} is retained at $b=2$, although not at $b=1$. Since none of the precoders accounts for the above impairments, they leave a common distortion floor that also limits unquantized \gls{wmmse}. This floor narrows the differences between the precoders, so that $\Delta_{\mu}$ remains below its simulated value in all configurations, and dominates the remaining quantization distortion at $b=3$: for $K=1$, the \gls{gnn} gains only $0.2$~bits/channel use from $b=2$ to $b=3$, and calibrated IDE hardly improves. With $b=3$, the \gls{gnn} reaches $78\%$ and $86\%$ of the mean sum rate of unquantized \gls{wmmse} for $K=1$ and $K=2$, respectively.

\section{Conclusions}
\label{sec:tp_conclusion}

This paper addressed the nonlinear precoding problem that low-resolution \glspl{dac} create in \gls{cfmmimo}. The proposed \gls{gnn} selects the levels of all \glspl{ap} per symbol vector in one forward pass and is trained on the sum rate over all symbol vectors of a channel. At the \gls{snr} used for training, it outperformed quantized \gls{wmmse}, mostly even with one bit fewer, and exceeded IDE with 2- and 3-bit levels except for 2-bit levels with six users, whereas IDE remained stronger with 1-bit levels and multiple users. In \gls{ota} measurements on Techtile, the ranking of the precoders held under real hardware impairments, with the 2-bit \gls{gnn} exceeding both 3-bit baselines. In the CPU benchmark for $K=6$ and $b=2$, the \gls{gnn} had a lower median processing time per block than both IDE variants when using $16$ threads. Future work includes training under residual phase offsets and \gls{ap} amplitude errors, and \gls{ota} validation with physical low-resolution \glspl{dac}.

\section*{Acknowledgment}
The authors would like to thank Gilles Callebaut and Jarne Van Mulders for their help with the \gls{ota} validation.

\printbibliography

\end{document}